\documentclass[reqno]{amsart}
\usepackage{graphicx} 
\usepackage{amsaddr}
\usepackage[dvipsnames]{xcolor}

\usepackage{float}

\usepackage[shortlabels]{enumitem}
\usepackage[numbers,sort&compress]{natbib}
\usepackage{braket}
\usepackage{mathtools}
\usepackage{url}
\usepackage{physics}
\usepackage[left=24mm,right=24mm,top=35mm]{geometry} 
\usepackage[T1]{fontenc}
\usepackage{bm}
\usepackage{tabularx}

\def\ad{^{\dagger}}

\usepackage[makeroom]{cancel}
\usepackage[toc,page]{appendix}
\definecolor{C1}{RGB}{52, 89, 149}
\definecolor{C2}{RGB}{251, 77, 61}
\definecolor{C3}{RGB}{3, 206, 164}
\definecolor{C4}{RGB}{202, 21, 81}
\definecolor{C5}{RGB}{180,77,155}
\usepackage{hyperref}
\hypersetup{colorlinks=true, linkcolor=C5, citecolor=C5, urlcolor=C5}

\usepackage{tikz}
\tikzset{every picture/.style=remember picture}

\usepackage{pgfplots}
\usepackage[utf8]{inputenc}
\usepackage{amsthm}
\usepackage{bbm}
\usepackage{comment}
\usepackage{mathdots}
\usepackage{verbatim}
\usepackage{nccmath}
\usepackage{amsfonts}
\usepackage{thm-restate}
\usepackage{thmtools}
\usepackage{capt-of}
\usepackage{booktabs}

\usepackage{amssymb}
\usepackage{dsfont}

\newcommand{\lm}{\lambda }
\newcommand{\sg}{\sigma }
\newcommand{\om}{\omega }

\tikzset{qubit/.style={circle,draw,thick,fill=blue!5,minimum size=7mm,inner sep=1pt},
  leaf/.style={font=\small,inner sep=2pt},
  spectator/.style={draw=orange!75!black,text=orange!65!black},
  edge/.style={thick},port/.style={font=\scriptsize,fill=white,inner sep=1pt}}

\usetikzlibrary{arrows.meta}
\DeclareMathOperator*{\expect}{\mathbb{E}}
\DeclareMathOperator*{\Var}{Var}
\DeclareMathOperator*{\E}{\mathbb{E}}

\newcommand{\ot}{\otimes}

\newcommand{\mcn}{\mathcal{N}}

\newcommand{\mcs}{\mathcal{S}}

\newcommand{\mco}{\mathcal{O}}

\newcommand{\mca}{\mathcal{A}}

\newcommand{\mbc}{\mathbb{C}}
\newcommand{\mbr}{\mathbb{R}}

\newcommand{\mbz}{\mathbb{Z}}
\newcommand{\mbe}{\mathbb{E}}
\newcommand{\mst}{\mathsf{T}}

\DeclareMathOperator{\Ad}{Ad}

\newcommand{\mfh}{\mathfrak{h}}
\newcommand{\mfg}{\mathfrak{g}}
\newcommand{\mfa}{\mathfrak{a}}
\newcommand{\g}{\mathfrak{g}}

\newcommand{\mfsu}{\mathfrak{su}}

\newcommand{\mfso}{\mathfrak{so}}
\newcommand{\mfsl}{\mathfrak{sl}}

\newcommand{\x}{\boldsymbol{x}}
\newcommand{\bg}{\boldsymbol{g}}

\usetikzlibrary{arrows.meta,decorations.pathreplacing}
\definecolor{ink}{HTML}{185762}
\definecolor{warm}{HTML}{B5562B}

\def\tt{^{\otimes t}}

\def\tn{^{\otimes n}}

\newcommand{\id}{\mathds{1}}
\renewcommand{\a}{\alpha}
\renewcommand{\b}{\beta}

\newcommand{\sket}[1]{| #1 \rangle}

\newcommand{\sketbra}[2]{|#1  \rangle \! \langle  #2 |}

\pgfplotsset{compat=1.18}

\begin{document}

\bibliographystyle{IEEEtran}
 
\title[Efficient pretty good measurements]{Efficient pretty good measurements}

% \author{\vspace{-5mm} 
% People\textsuperscript{1}}
% \address{\textsuperscript{1}Places}

\author{\vspace{-5mm}{ \NoCaseChange{Maxwell  West\,\textsuperscript{1,2},  Vladyslav Visnevskyi\,\textsuperscript{3}, Dmitry Grinko\,\textsuperscript{4} and  Mart\'{i}n Larocca\,\textsuperscript{1,2}}}}
\address{\small \textsuperscript{1}Theoretical Division, Los Alamos National Laboratory, Los Alamos, New Mexico 87545, USA}
\address{\small \vspace{-2mm}\textsuperscript{2}Quantum Science Center, Oak Ridge, TN 37931, USA}
\address{\small \vspace{-2mm}\textsuperscript{3}Centre for the Mathematics of Quantum Theory (QMATH), University of Copenhagen, Denmark}
\address{\small \vspace{-2mm}\textsuperscript{4}QuSoft, Institute for Logic, Language and Computation, and Korteweg-de Vries Institute for Mathematics, University of Amsterdam, The Netherlands}
% \address{\textsuperscript{3}Information Sciences, Los Alamos National Laboratory, Los Alamos, New Mexico 87545, USA}
\thanks{\textcolor{C1}{westm@lanl.gov}\nopunct}

\begin{abstract}{Optimally discriminating elements of a known set of states is a central problem in quantum information theory. When the target set of states is uniformly distributed over the orbit of a compact group acting on a reference state, the so-called pretty good measurement (PGM) is sample-complexity optimal for this task. Unfortunately, it is not known how to efficiently implement  the PGM in general, nor in many cases of interest. Here we develop a new approach to implementing the PGM, showing that it may be simulated   via a short sequence of  weak measurements, combined with some classical post-processing.  As two applications of our framework we give the first efficient implementation of Keyl's measurement for mixed state tomography, and the first efficient implementation of sample-optimal pure fermionic Gaussian state tomography. 
}
\end{abstract}

\maketitle

\tableofcontents

\section{Introduction}
The \textit{pretty good measurement} (PGM)~\cite{hausladen1994pretty} is a natural and well-known measurement that has found applications in state discrimination~\cite{eldar2001quantum,chiribella2004covariant,eldar2004optimal,haah2017sample}, quantum algorithms~\cite{bacon2005optimal,moore2005distinguishing}, quantum communication~\cite{hausladen1996classical,cheng2023simple} and quantum teleportation protocols~\cite{ishizaka2008asymptotic,leditzky2022optimality}. Despite leading to sample-optimal protocols in  a diverse range of situations, however, its practicality is often limited by the difficulty of actually implementing it; indeed, despite having a simple analytic form, it is in general very unclear whether it is possible  to implement the PGM corresponding to a given set of states in polynomial time~\cite{pelecanos2026debiased, gilyen2022quantum}.   \\

\begin{figure}
    \centering
\begin{tikzpicture}[
  line cap=round, line join=round,
  heading/.style={font=\sffamily\bfseries, text=black!85},
  note/.style={font=\small\sffamily, inner sep=2pt},
  flow/.style={draw=ink, line width=.85pt, -{Stealth[length=4.5pt]}},
  record/.style={draw=warm, line width=.85pt},
  pics/filter/.style={code={
    \begin{scope}[yslant=.32]
      \draw[draw=ink, fill=ink!10, line width=.85pt, rounded corners=1.5pt]
        (-.35,-.52) rectangle (.35,.52);
      \clip[rounded corners=1pt] (-.29,-.46) rectangle (.29,.46);
      \begin{scope}[rotate=#1]
        \foreach \offset in {-.4,-.2,0,.2,.4}
          \draw[ink!75,line width=.7pt] (\offset,-.65) -- (\offset,.65);
      \end{scope}
    \end{scope}
  }}
]
  \node[] at (0,1.14) {$t$  copies};
  \node[] at (5.65,1.14) {$L$ weak filter rounds};
  \node[] at (11.65,1.14) {State estimate};

  % The stack travels through the whole sequence of weak measurements.
  \foreach \offset in {.24,.12,0}{
    \draw[shift={(\offset,\offset)}, draw=ink, fill=ink!5,
          line width=.8pt, rounded corners=2pt]
      (-.63,-.51) rectangle (.41,.34);
  }
  \node[text=ink] at (-.11,-.085) {\large $|\psi\rangle$};

  \node[text=ink] at (2.05,0.65) {random};
  \draw[flow] (.90,0) -- (3.20,0)
    node[midway,above=2pt,text=ink] { rotation}
    node[midway,below=2pt,note,text=ink] {$\pi_\lm(h^{-1})$};

  \pic at (3.79,0) {filter=18};
  \pic at (5.44,0) {filter=-42};
  \pic at (7.51,0) {filter=-10};
  \draw[flow] (4.26,0) -- (4.96,0);
  \draw[ink,line width=.85pt] (5.91,0) -- (6.18,0);
  \node[text=ink,inner sep=0pt] at (6.48,0) {$\cdots$};
  \draw[flow] (6.78,0) -- (7.03,0);

  % The measured labels feed the classical product in chronological order.
  \foreach \x/\index in {3.79/1,5.44/2,7.51/L}
    \node[text=warm!85!black] at (\x,-.87) {$g_{\index}$};
  \draw[record,decorate,decoration={brace,mirror,amplitude=4pt}]
    (3.51,-1.12) -- (7.79,-1.12);
  \node[inner sep=3pt] (product) at (5.65,-1.64)
    {$M=F_{g_L}\cdots F_{g_1}$};
  % \node[anchor=east,text=warm!85!black] at (product.west) {Classically store };

  % The orbit is drawn as a Bloch sphere for the qubit example.
  \begin{scope}[shift={(11.65,0)}]
    \fill[ink!3] (0,0) circle[radius=.72];
    \draw[ink!42,densely dashed] (-.72,0)
      arc[start angle=180,end angle=0,x radius=.72,y radius=.21];
    \draw[ink!62] (-.72,0)
      arc[start angle=180,end angle=360,x radius=.72,y radius=.21];
    \draw[ink!80,line width=.8pt] (0,0) circle[radius=.72];
    \draw[record,line width=1.15pt] (0,0) -- (.38,.45);
    \fill[ink!75] (0,0) circle[radius=1.15pt];
    \fill[warm] (.38,.45) circle[radius=2.8pt]
      node[right=7pt,text=warm!85!black] {$hk_R$};
  \end{scope}
  \draw[record,-{Stealth[length=4.5pt]}]
    (product.east) -- (7.58,-1.64)
    .. controls (8.57,-1.64) and (8.12,-.04) .. (9.12,-.04)
    -- (10.80,-.04);
  \node[anchor=south,text=warm!85!black] at (9.83,.03) {KAK};
  \node[anchor=north,text=warm!85!black] at (9.83,-.11)
    {$M=k_L e^ak_R^{-1}$};
\end{tikzpicture}
\setlength{\captionindent}{5pt}
    \caption{The high-level structure of our approach to implementing the pretty good measurement for a coherent group orbit. We begin by applying a Haar random group element $h^{-1}$ to (all copies of) our state, and then pass the resulting states through a sequence of \textit{filters}. Each filter reveals a group element, from the resulting sequence of which we (classically) construct an element $M$ of the complexification of our group. We then perform a KAK decomposition~\cite{knapp2013lie}   $M=k_L e^ak_R^{-1}$, and return the element $hk_R$.}
    \label{fig:1}
\end{figure}
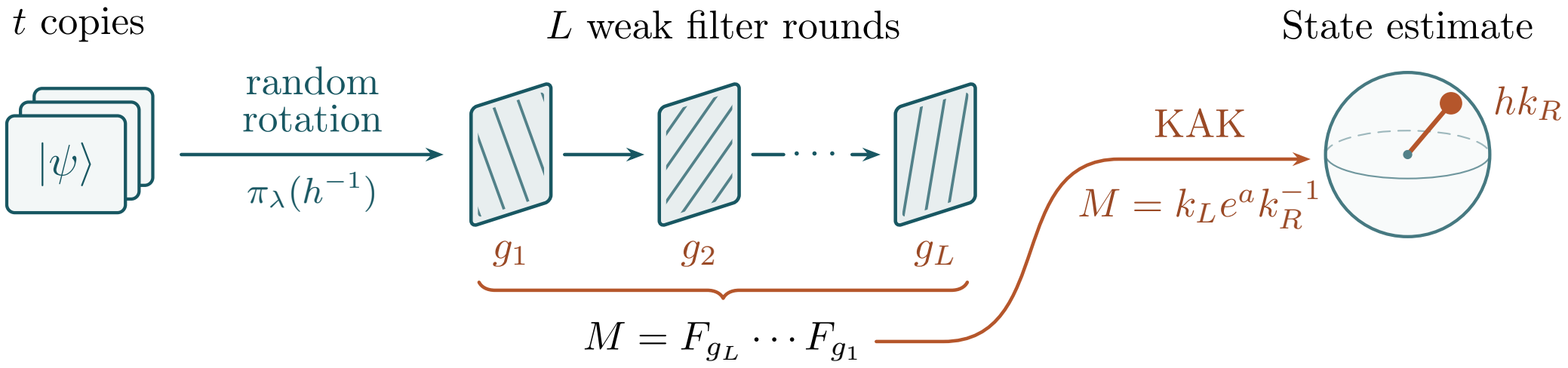

In this work we will develop a framework for efficiently applying the PGM in the setting of   \textit{generalised coherent states}; that is, a set of states which constitute the orbit of a (compact Lie) group $G$ acting on a so-called highest weight state~\cite{fulton1991representation}. In particular, we will consider the problem of learning a state $\ket\psi$ promised to be sampled uniformly from such an orbit, given access to $t$ copies of $\ket\psi$. For this problem, the associated PGM is known to be optimal with respect to sample-complexity. At a high-level, our construction has three steps (see Figure~\ref{fig:1}). We begin (for technical reasons) by rotating the copies of our state  by the action of a group element drawn uniformly randomly from the group. The second step   consists of making a sequence of $L$ ``gentle'' measurements on $\ket\psi\tt$, which reveal a succession of group elements $g_1,\ldots, g_L$, each of which has  the property that its  action on a certain ``filtering operator'' in the complexification of $G$, yields an operator which has a large overlap with $\ket\psi$. As we shall see, different choices of this filter will lead to different protocols. In the third step, we show that by classically post-processing our recorded group elements, we can produce a group element which has effectively been  sampled from   the same distribution as that induced by the PGM. Our task, then, will be to find a choice of this  filtering operator so   that the filtering measurements can be performed efficiently, and such that the number $L$ of required measurements does not scale too badly.  We remark that a conceptually similar line of work on realising POVMs through weak measurements exists in Refs.~\cite{shojaee2018optimal,jackson2019implement,jackson2023simultaneous}; our contribution can in a sense be thought of as a discretisation of their approach, suitable for  implementation on a gate-based quantum computer, along with analysis of the representations for which this can  be done efficiently.  \\

Our first application is to the tomography of (pure) fermionic Gaussian states. Both the tomography of such states~\cite{aaronson2021efficient,o2022fermionic,fanizza2024efficient,chen2026optimal,bittel2025optimal} and the testing of whether a given state is of this form~\cite{bittel2025optimal,mele2024efficient,lyu2024fermionic,walter2025random,tarabunga2026fermionic,haug2026practical,west2026fermionicgaussianity,rad2026testing,iyer2026optimal} have received significant attention in recent years, with the testing problem now resolved optimally~\cite{west2026fermionicgaussianity,rad2026testing,iyer2026optimal}, as well as the sample complexity of tomography~\cite{chen2026optimal}. The sample-optimal tomography algorithm  of Ref.~\cite{chen2026optimal} simply consists of performing  a  PGM over the  set of pure fermionic Gaussian states; our construction will make this computationally efficient also. Our second application is to the so-called  \textit{Keyl-measurement}~\cite{keyl2005estimating,keyl2006quantum}, which yields a sample-optimal protocol for generic mixed state tomography. In the Keyl protocol one begins by performing weak Schur sampling on one's copies of the target state, and then a PGM on the resulting subspace. The first step is well-known to be efficiently implementable via a standard Schur transform~\cite{bacon2006efficient}, but the efficiency of the second step has remained a notable open problem~\cite{pelecanos2026debiased}, which we resolve here.

\section{Preliminaries}\label{sec:prelim}
We begin by recalling some elementary details of the pretty good measurement. 
Let us consider a set $\{\ket{\psi_i}\}_{i=1}^M$ of states. The corresponding PGM~\cite{hausladen1994pretty}  has effects given by $E_i = M^{-1}\rho^{-1/2}\ketbra{\psi_i}\rho^{-1/2}$, where $\rho=M^{-1}\sum_i \ketbra{\psi_i}$. While we will be concerned only with this sort of ``uniform PGM'', one could more generally imagine having in mind a  non-uniform probability distribution over the set of states, and consider effects weighted by the probability of the corresponding state. A second generalisation (which will be of importance to us) is to infinite families of states, where the uniform probability factor $M^{-1}$ will be replaced by a general measure. Indeed, let us immediately specialise to our target setting. Suppose we have a compact, connected, semisimple Lie group\footnote{For a review of the relevant aspects of Lie theory, see Appendix~\ref{sec:la}} $G$, an irreducible representation $V_\omega$ of $G$, and a highest weight vector $\sket{v^{(\omega)}}$ of  $V_\omega$. We will consider the set of states given by the orbit of $G$ on $\sket{v^{(\omega)}}$, i.e. $\{\pi_\omega(g)\sket{v^{(\omega)}}\,|\,g\in G\}$, where we use $\pi_\omega(g)$ to denote the representing element of $g$ in the representation $V_\omega$. We call such states generalised coherent states. When the representation under consideration is clear we will drop the explicit dependence of the highest weight vector on it,    writing more generally $\ket{v_g}:=\pi_\omega(g)\sket{v^{(\omega)}}$. \\

In the context of state discrimination, it is particularly natural to consider tensor products of a given irreducible representation, corresponding to the setting of being given multiple copies of a state. In particular, we will imagine throughout this work that we have $t$ copies of a generalised coherent state coming from a fixed irrep $\om$,   who then collectively live in the $G$-irrep $V_\lm$, where $\lm=t\om$~\cite{fulton1991representation},  and the highest weight vector of $V_\lm$  is given by  $\sket{v^{(\omega)}}\tt$. In this setting, the corresponding PGM simplifies nicely, as we have (with $\mu_G$ the Haar measure on $G$)
\begin{equation*}
    \rho = \int_{g\sim\mu_G} \big(\pi_\omega(g) \sketbra{v^{(\omega)}}{v^{(\omega)}}\pi_\omega(g)\ad\big)\tt=   \int_{g\sim\mu_G} \pi_\lm(g) \sketbra{v^{(\lm)}}{v^{(\lm)}}\pi_\lm(g)\ad = \frac{1}{D_\lm}\id_{V_\lm},
\end{equation*}
where in the last equality we have used Schur's lemma~\cite{fulton1991representation}. The nice thing about this calculation is that it    immediately implies $\rho^{-1/2}=\sqrt{D_\lm}\id_{V_\lm}$, so that our PGM effects are given by $E_g = D_\lm \ketbra{v_g}{v_g}\tt d\mu_G(g) $.\\

In large part because of the dramatic simplification of $\rho$ noted above, it is possible to  directly analyse the success probability of this PGM for our state discrimination task under a uniform prior distribution. That is, we imagine the ``truth'' is a state $\ket{v_y}$ given by acting on the highest weight state with a Haar random $g$, and consider the probability density of the PGM outputting a given state $\ket{v_x}$. This probability density is simply given by ${\rm tr}\,[E_x\ketbra{v_y}{v_y}\tt ] =D_\lm q^t$,  where $q=\lvert \braket{v_x}{v_y}\rvert^2$. 
Evidently, then, by taking more copies of the unknown state, our probability density will increasingly concentrate around the correct answer $\ket{v_y}$; the question is how many copies we will need to take in order to obtain a ``close'' answer with   a given success probability. Formally, given an arbitrary semisimple Lie group $G$ with Lie algebra $\mfg$, for the uniform coherent state learning problem on an irrep $V_\om$ of $G$ we find\footnote{Via a generalisation of the calculation of Appendix C3 of Ref.~\cite{chen2026optimal}} 
\begin{restatable}{lem}{lemsample}\label{lem:samplecomp}
 The $t$-copy PGM returns a guess within trace distance $\varepsilon$ of the truth with probability at least $1-\delta$ for $t\in\mco(\varepsilon^{-2}(m+\log(1/\delta)))$, where $m$ is   the number of  positive roots $\b$ of   $\mfg$  such that $(\omega,\beta)>0$.
\end{restatable}

The proofs of this and the subsequent lemmas may be found in  Appendix~\ref{sec:fm}.  
We remark that the quantity $m$ in Lemma~\ref{lem:samplecomp} is bounded above by $\dim\g$, and that one can see Appendix~\ref{sec:la} for a review of  Lie algebraic concepts such as roots and the inner product in weight-space.  The fact that the sample complexity is proportional to this quantity $m$   (as opposed to, for example, the naive guess of $\dim \g$) may be understood intuitively through the decomposition $\mfg\cong \mfh\,\oplus\,(\bigoplus_{\beta > 0}\mathfrak g_\beta) \oplus (\bigoplus_{\beta < 0}\mathfrak g_\beta)$ of $\mfg$ into its Cartan subalgebra and   positive and negative root-spaces. Indeed, the Cartan subalgebra stabilises $\ket{v_\om}$ (up to a phase) and both the raising operators and the lowering operators that happen to be orthogonal to $\ket{v_\om}$ (i.e. satisfy $(\om,\b)=0$) annihilate $\ket{v_\om}$, leaving $m$ independent directions in the tangent space of the orbit of $G$ at the point $\ket{v_\om}$. 
One cannot in general improve upon this sample complexity, as it is for example optimal in the case of fermionic Gaussian state tomography~\cite{chen2026optimal}, where what we call $m$ is (roughly) the square of the number of fermionic modes.

\section{The general case}\label{sec:gc}
We now go through our general construction for establishing the (in general $t$-copy) PGM corresponding to  the uniform orbit of a semisimple Lie group on a highest weight state. As alluded to in the introduction, there are three steps, two of them substantial (see Figure~\ref{fig:1}). In the first step, we generate a Haar random $h\sim\mu_G$, and apply (its inverse) to all of the copies of our state. We will come back to the importance of this later, but for now let us simply move on to step two. We begin step two by picking a Hermitian element $H_0$ of the complexification $\mfg^\mbc$ of the Lie algebra $\mfg$ of our Lie group $G$, and a ``filter strength'' $s>0$.  For each $g\in G$ we then define the ``filter pointing along $g$'' as $F_g=g\exp(sH_0)g^{-1}$, and the normalisation constant
% \footnote{Note that by the semisimplicity of $G$ we have $\tr[d\pi_\lambda(H_0)]=0$, so that by Jensen's inequality $Z_\lm=D_\lambda^{-1}\tr\exp (2s\,d\pi_\lambda(H_0))\geq \exp \big(D_\lambda^{-1}\tr2s\,d\pi_\lambda(H_0)\big)=\exp 0=1$.} 
$Z_\lambda=D_\lambda^{-1}\tr\exp (2s\,d\pi_\lambda(H_0))$, where $d\pi_\lambda$ is the representation at the level of the Lie algebra. On $V_\lambda$, then, our filter acts as the positive operator $\pi_\lambda(F_g)=\pi_\lambda(g)\,e^{sA}\,\pi_\lambda(g)^\dagger$, where to simplify the notation a little we will often use  $A=d\pi_\lambda(H_0)$. We will  also find it useful to work with the normalised Kraus operators $K_g=Z_\lambda^{-1/2}\,\pi_\lambda(F_g)$. In fact, the $K_g\ad K_g dg$ form a POVM (the fact that they integrate to something proportional to the identity on $V_\lambda$ follows as usual from Schur's lemma, and it is easy to see that the normalisation by $Z_\lm$ fixes the constant correctly).  Measuring repeatedly with respect to these filters is the first main step in our construction (see Figure~\ref{fig:1}). Admittedly, it is not immediately clear whether such a POVM can be implemented efficiently; by introducing some ancillae registers, however, it turns out to be possible. Specifically, we find (see Appendix~\ref{sec:fm} for full details):

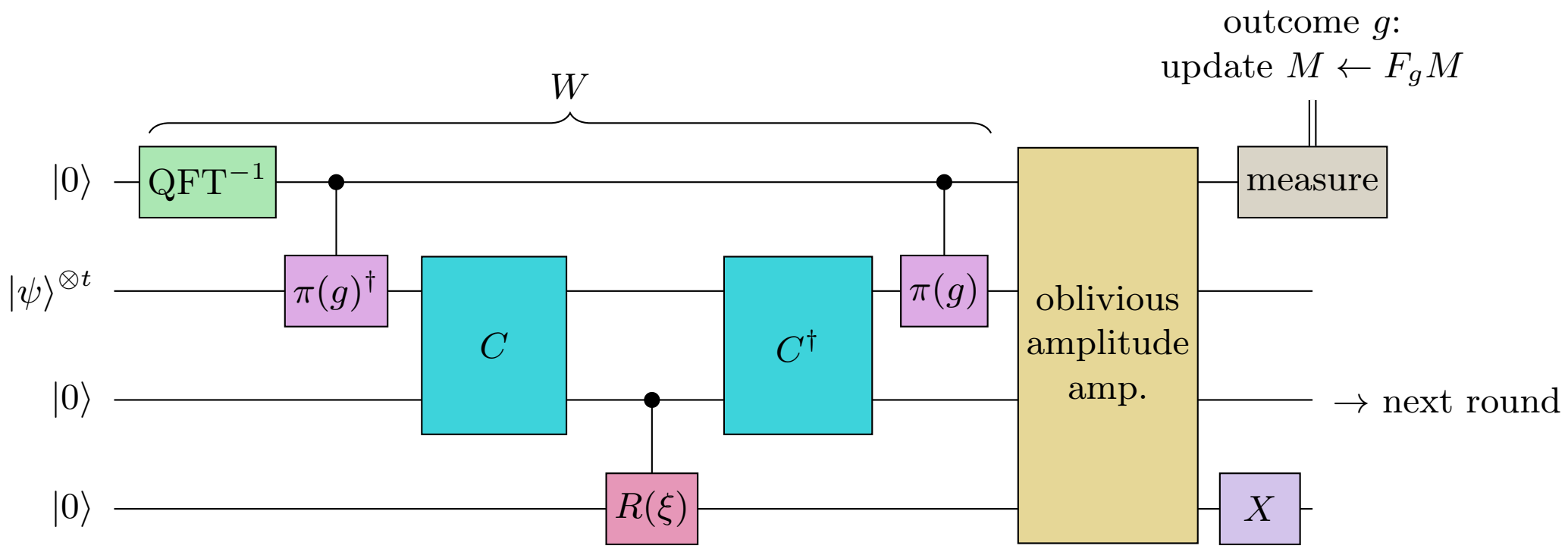
\begin{figure}[t]
\centering
\begin{tikzpicture}[x=1.02cm,y=0.95cm,
  gate/.style={draw,fill=white,minimum height=0.62cm,minimum width=0.7cm,
    font=\small,inner sep=2pt,align=center},
bgate/.style={draw,fill={rgb,255:red,61;green,211;blue,219},minimum height=0.62cm,minimum width=0.7cm,
    font=\small,inner sep=2pt,align=center},
  dot/.style={circle,fill,inner sep=1.4pt}]
\foreach \y/\lab in {3/{$\ket{0}$},2/{$\ket\psi\tt $},1/{ $\ket0$},0/{ $\ket0$}}{
  \draw (0,\y) -- (10.25,\y);
  \node[anchor=east,font=\small] at (-0.05,\y) {\lab};}
\node[gate,fill={rgb,255:red,171;green,231;blue,179}] at (0.8,3) {QFT${}^{-1}$};
\draw (1.9,3) node[dot]{} -- (1.9,2);
\node[gate,fill={rgb,255:red,221;green,171;blue,229}] at (1.9,2) {$\pi(g)^\dagger$};
\node[bgate,minimum height=1.55cm] at (3.25,1.5) {\ \ \ \ $C$\ \ \ \ };
\draw (4.6,1) node[dot]{} -- (4.6,0);
\node[gate,fill={rgb,255:red,230;green,151;blue,184}] at (4.6,0) {$R(\xi)$};
\node[bgate,minimum height=1.55cm] at (5.85,1.5) {\ \ \, $C\ad$\, \ \ };
\draw (7.1,3) node[dot]{} -- (7.1,2);
\node[gate,fill={rgb,255:red,221;green,171;blue,229}] at (7.1,2) {$\pi(g)$};
\draw[decorate,decoration={brace,amplitude=5pt}] (0.3,3.45) -- (7.5,3.45)
  node[midway,above=5pt,font=\small] {$W$};
\node[gate,minimum height=3.45cm,minimum width=1.3cm,fill={rgb,255:red,230;green,215;blue,151}] at (8.5,1.5)
  {oblivious\\amplitude\\amp.};
\node[gate,fill={rgb,255:red,217;green,212;blue,199}] (meas) at (10.25,3) {measure};
\draw[double,double distance=1.2pt] (meas.north) -- ++(0,0.42)
  node[above,font=\small,align=center] {outcome $g$:\\update $M\leftarrow F_gM$};
\node[right,font=\small] at (10.3,1) {$\to$ next round};
\node[gate,fill={rgb,255:red,211;green,196;blue,235}] at (9.8,0) {$X$};
% \node[right,font=\small] at (10.3,0.5) {$\to$ reset};
\end{tikzpicture}
\setlength{\captionindent}{5pt}
\caption{Implementing a single  filter measurement. The top register is the group algebra $\mbc[G]$ (which is put into  a uniform superposition by an inverse QFT), the second register is $V_\lm$, and the remainder are ancillae. $C$ is any unitary which satisfies $C(\ket x\ket 0) = \sum_\xi (\Pi_\xi\ket{x})\ket{\xi}$, where  $A=\sum_\xi \xi\,\Pi_\xi$ is the spectral decomposition of $A$.  The   rotation $R(\xi)$ sets the amplitude of $\ket1$ (``success'') of the final ancilla to $e^{s\xi}/(2\sqrt{Z_\lambda})$, from which we can show that, conditioned on being in the success branch, applying the block $W$ followed by measuring the group algebra will exactly implement our target POVM. As we can also show that a single round of $W$ has amplitude exactly $1/2$ on the success branch (for every input), one step of oblivious amplitude amplification~\cite{berry2014exponential}  makes it succeed with certainty. Measuring the group register label then applies the Kraus operator $K_g$   to the data.}
\label{fig:round}
\end{figure}

\begin{restatable}{lem}{lemcirc}\label{lem:circ}
    The circuit depicted  in Figure~\ref{fig:round} performs a single filter measurement.
\end{restatable}

At a high level, the idea is to simulate our target POVM by doing some computation and then measuring a group register label $\mbc[G]$. For now we make the formal assumption that $\mbc[G]$ has orthogonal basis vectors $\ket g$ for each of the (in general uncountably infinitely many) $g\in G$, which we initialise via an ``inverse-QFT'' in the state $\int_{g\sim\mu_G} \ket{g}$ (with the details of a finite-dimensional approximation scheme discussed in Appendix~\ref{sec:finite}, where we also discuss   the details of efficiently performing  controlled group operations from that register). There are a few further important points: first, we will need to be able to compute  the eigenvalues of $A$ into an ancilla (the third register from the top in Figure~\ref{fig:round}); that is,  we want to be able to apply a unitary $C$ such that, if  the spectral decomposition of $A$ is $A=\sum_\xi \xi\,\Pi_\xi$, where $\Pi_\xi$ projects onto the eigenspace with eigenvalue $\xi$, we have $C(\ket x\ket 0) = \sum_\xi (\Pi_\xi\ket{x})\ket{\xi}$ (we don't care how $C$ acts when the ancilla is non-zero). While one cannot  in general expect  this to be efficient, when $H_0$ lies in the Cartan subalgebra, each such eigenspace is a sum of weight spaces, with a weight vector of  weight $\mu$ having eigenvalue $\xi=\mu(H_0)$; in practice this will allow us to  read off these eigenvalues by reversible arithmetic (as we shall see in our examples). Now, as we show in the proof of  Lemma~\ref{lem:circ}, a controlled  rotation of  the ``flag  ancilla'' from $\ket 0$ to  $q_\xi\ket0+p_\xi\ket1$, where\footnote{Note that this  restricts the allowed values of $s$, which must be chosen so that these amplitudes do not exceed one} $p_\xi= e^{s\xi}/(2\sqrt{Z_\lambda})$, and $q_\xi=\sqrt{1-p_\xi^2}$, followed by undoing $C$ and the group action, nearly puts us in a position where simply measuring the group algebra register performs the measurement we seek (which, recall, is with respect to $K_g\ad K_g dg$). In fact, what happens is that, \textit{conditioned on the flag ancilla happening to be measured  in the state $\ket 1$}, measuring the group algebra implements our desired measurement. Remarkably, however, we show (again, the details are in the proof of Lemma~\ref{lem:circ} in Appendix~\ref{sec:fm}) that the amplitude of this successful branch is exactly 1/2 (independent of the input),
so that a single round of oblivious amplitude amplification~\cite{berry2014exponential} brings us to the success branch with certainty. At this point, simply measuring the group algebra is equivalent to having implemented our target measurement on the initial state, with the state $\ket x$ of the $V_\lm$ register collapsing to $K_g\ket x/\|K_g\ket x\!\|$ for the measured $g$.  We perform such a filter $L$ times (with the minimum required value of $L$ to be established later), and keep a classical record of the measured elements $\boldsymbol{g}=(g_1,\ldots,g_L)$. This concludes the second step of our construction. \\

At the beginning of this third step of our procedure, we have (neglecting for a second  our original rotation by a random $h^{-1}$) effectively applied the 
Kraus operator $Z_\lambda^{-L/2}\pi_\lambda(M)$, with $M=F_{g_L}\cdots F_{g_1}\in G_{\mathbb C}$, the complexification of our group $G$. 
The corresponding effect (i.e., the operator whose expectation is the probability density of having measured $\boldsymbol{g}$) is $\widetilde{E}(\boldsymbol g)=\pi_\lambda(M)^\dagger\pi_\lambda(M)$. Now, every element of $G_{\mathbb C}$ has a \emph{Cartan decomposition}\footnote{If you like, this is the KAK decomposition coming from the fact that $G_\mbc/G$ is a symmetric space; indeed, note that $\mfg^\mbc=\mfg\oplus_\mbr i\mfg$ is a symmetric space decomposition} $M=k_L\exp(a)\,k_R^{-1}$, where $k_L,k_R\in G$ and $a$ is in the closed
  positive Weyl chamber $\mathfrak{a}_+$; for example, for $\mathbf{GL}(d,\mathbb C)$ this is just the usual singular value decomposition. This left unitary $k_L$ then cancels in the effect, and $\widetilde{E}(\boldsymbol g)=\pi_\lambda(k_R)\,e^{2d\pi_\lambda(a)}\,\pi_\lambda(k_R)^\dagger$.  The middle factor is diagonal in any weight basis of $V_\lm$, with eigenvalue $e^{2\mu(a)}$ on a weight $\mu$. As every weight of $V_\lambda$ has the form $\mu=\lambda-\sum_i n_i\alpha_i$ with $n_i\ge0$, and $\alpha_i(a)\ge0$ because $a$ is in the positive chamber, we then have  $\mu(a)\le\lambda(a)$. It follows that the top eigenvector of  $\widetilde{E}(\boldsymbol g)$ is the coherent state $\pi_\lambda(k_R)\ket{v_\lambda}$, and we can write
\begin{equation}\label{eq:h}
\widetilde{E}(\boldsymbol g)=e^{2\lambda(a)}\pi_\lambda(k_R)\ketbra{v_\lambda}\pi_\lambda(k_R)\ad+S(\boldsymbol g),    
\end{equation}
where $S(\boldsymbol g)\succeq0$ and, writing $\chi_\kappa(a)=\tr\exp(2d\pi_\kappa(a))$, we have $\tr S(\boldsymbol g)=\chi_\lambda(a)-e^{2\lambda(a)}$. Penultimately, recalling step one, we see  that  the total procedure has effects given by $Z_\lambda^{-L}\pi_\lambda(h)\widetilde{E}(\mathbf g)\pi_\lambda(h)^\dagger$; finally, we declare the outcome of our measurement to be $hk_R$.  \\

To be clear about the logic, recall that the   PGM   is going to return a guess as to the group element relating the given unknown state  to the highest weight state, so we too should return a group element; the way we do it is to randomly rotate our initial states with a sampled $h^{-1}$, perform the above sequence of filters to obtain a sequence of elements $\boldsymbol{g}$, perform (classically) a KAK decomposition to obtain $k_R$, and then declare that our answer is $hk_R$. What remains to be seen is whether our guess is actually closely approximating the guess that the PGM would make. Formally, recall that as a POVM the PGM   assigns to every measurable set $C\subseteq G$
of possible answers some effect $M_\lambda(C)$, such that the probability of observing the event $C$ (given an input state $\sg$) is $\tr[M_\lambda(C)\sg]$. What we are able to show is: 

\begin{restatable}{lem}{lemclose}\label{lem:close}
  For any measurable set $C\subseteq G$, the effect $M^{(L)}(C)$ given by our setup (with $L$ filter steps) satisfies $M^{(L)}=(1-r_L)\,M_\lambda+R_L$, where $r_L= Z_\lambda^{-L} D_\lambda^{-1}\int d\boldsymbol{g}\, [\chi_\lambda(a)-e^{2\lambda(a)}]$, and $R_L$ is a (subnormalised) POVM.
\end{restatable}

Evidently, then, if we can take a number $L$ of filter rounds such that $r_L$ is small, we will have  well-approximated the PGM; in particular, it is easy to see that, for any measurable set $C$ of outcomes, and any input state $\sg$, the probabilities assigned to the event $C$ by our approximation and the exact PGM differ by at most $r_L$. Let us call this  property  of never assigning a probability which differs by more than $\eta$ from  the PGM ``$\eta$-approximating the PGM''.\\ 

Now, in order to get a good bound on $r_L$ we need to introduce a few representation theoretic quantities. Specifically, suppose that our Lie algebra decomposes as $\mfg\cong\bigoplus_i\mfg_i$ into simple components, and that our filter $H_0$ has components $(H_0)_j$ with respect to this decomposition. Further, let $\mcs$ denote the set of simple roots that have a positive inner product with $\lm$, and $\varrho$ the so-called Weyl vector~\cite{fulton1991representation}. Then, with 
\begin{equation}\label{eq:gamma}
    \Gamma=\Bigg[\min_j\frac{\|(H_0)_j\|^2}{\dim\mathfrak g_j}\Bigg]\bigl\|d\pi_{\lambda+\varrho}(H_0)\bigr\|_\infty^{-2}\min_{\alpha\in\mcs }(\lambda,\alpha),
\end{equation}
we  can show that $r_L\sim \exp(-\Gamma L)$, so that $\Gamma$ is a sort of ``per-round decay rate of the error'', and we will need to take a number of rounds scaling as $\Gamma^{-1}$. First, let us try to get some intuition for why $\Gamma$ takes the form that it does. The first term in Eq.~\eqref{eq:gamma} is penalising any $H_0$ that is not well-spread  across all of the simple components of $\mfg$, so that our filters do not ``miss any directions'' (note that $g(H_0)_jg^{-1}\in\mfg_j$, so that our randomly rotated filters cannot ``rotate $H_0$ into $\g_j$ if it isn't already there'').  The second component comes from the filter strength $s$ itself. Recall that the controlled rotation uses amplitude $p_\xi=e^{s\xi}/(2\sqrt{Z_\lm})$, where $\xi$ is an eigenvalue of $d\pi_\lm(H_0)$, so that the natural scale of the filter is $s\sim \|d\pi_\lm(H_0)\|^{-1}_\infty$; this regime is the one which keeps $p_\xi\leq 1$. The fact that the precise dependence in Eq.~\eqref{eq:gamma} is on the norm in the   representation $\lm+\varrho$ instead of $\lm$ is something of a technical detail whose origins are in the so-called  Weyl-character formula (see Appendix~\ref{sec:la}). Finally, the third term in Eq.~\eqref{eq:gamma} comes from a sort of competition between the   values of $a$ evaluated on the highest and ``second highest'' weights of $V_\lm$. Indeed, from Eq.~\eqref{eq:h} we see that the magnitude of our departure from the exact PGM is governed by the extent to which $e^{2\lm(a)}$ is bigger than $e^{2\mu(a)}$ for $\mu\neq \lm$; as we find in the appendices, this can be related to the difference $C(\lm)-C(\mu)$ of the corresponding quadratic Casimirs. Indeed, for the ``second highest'' weights we have $\mu=\lm-\a$ for a simple $\a\in\mcs$; using the formula $C(\kappa)=(\kappa,\kappa+2\varrho)$ then produces $C(\lm)-C(\lm-\a)=2(\lambda,\alpha) $. The final term, therefore, is essentially saying that if there is a weight whose  eigenvalue on $a$ is close to that of $\lm$'s, then we will need to take many steps, because the term $S(\bg)$ in Eq.~\eqref{eq:h} is not so negligible. \\

\noindent
Formally, we find that the precise relation between $L$ and $\Gamma$ leads to
\begin{restatable}{thm}{thmmain}\label{thm:main}
   Pick a filter $H_0$ with non-zero overlap with each ideal of $\g$, and   strength $s=(1/10)\|d\pi_{\lambda+\varrho}(H_0)\bigr\|_\infty^{-1}$. Then our construction $\eta$-approximates the PGM after $L \in  \mco(\Gamma^{-1}(|\Phi^+|+\log (D_\lambda/\eta)))$ filter rounds; if in particular $\lm=t\om$ for some $t\ge 2$, then we can take $L \in \mco(\Gamma^{-1} \log (D_\omega/\eta))$.
\end{restatable}
We emphasise in particular the logarithmic dependence on the dimension of the representation in which our states are living in Theorem~\ref{thm:main}. The   technical challenge encountered in   our examples, therefore, will be to calculate $\Gamma$ and show that its scaling is polynomial in our desired variables.

\section{Efficient tomography of pure fermionic Gaussian states}\label{sec:fg}

Our first application is to the tomography of $n$-mode fermionic Gaussian states; that is, states generated by acting on a computational basis state with a \textit{matchgate circuit}~\cite{jozsa2008matchgates}. The analysis of such states has been the subject of much interest in the quantum learning theory literature~\cite{aaronson2021efficient,o2022fermionic,fanizza2024efficient,chen2026optimal,bittel2025optimal,mele2024efficient,lyu2024fermionic,walter2025random,tarabunga2026fermionic,haug2026practical,west2026fermionicgaussianity,rad2026testing,iyer2026optimal}, culminating on the tomography side in the recent work of Ref.~\cite{chen2026optimal}, where it was shown that  the optimal sample complexity of $\mco((n^2+\log(1/\delta))/\varepsilon^{2})$ is achievable in both the pure and mixed cases. In the pure case, this is simply given by the $t$-copy PGM (in the mixed case one first applies a random purification channel, and then the PGM on the resulting doubled space). To our knowledge, an efficient implementation of that PGM has not yet been achieved; applying Theorem~\ref{thm:main}, however, we find

\begin{restatable}{thm}{thmferm}\label{thm:ferm}
The PGM on $t\ge2$ copies of a pure fermionic Gaussian state of $n$ modes can be $\eta$-approximated in depth ${\rm poly}(n,t,\log(1/\eta))$; in particular our construction needs $L\in\mco\bigl(n^2t^{-1}(t+n)^2[n+\log(1/\eta) ]\bigr)$ layers.
\end{restatable}

In particular, the sample-optimal tomography procedure of Ref.~\cite{chen2026optimal} requires as mentioned $t\in\mco(n^2)$ 
copies of the state, so that our approach leads to a number of layers of order $\mco(n^5)$.  We remark that this scaling comes from using the second clause of Theorem~\ref{thm:main} (as our representation here is $\lm=t\om$, with $\om$ a spinor representation), so that we can use the bound involving $D_\om$ instead of $D_\lm$ (which one can show would entail adding roughly another factor of $n$ to the depth).
Armed with Theorem~\ref{thm:main}, obtaining Theorem~\ref{thm:ferm} becomes a two-step exercise. First, we need to bound the number of layers required by our construction. Having chosen a filter $H_0$ this becomes a relatively simple exercise in representation theory; we simply need to  calculate the various terms in Eq.~\eqref{eq:gamma}. In our proof of Theorem~\ref{thm:ferm} we take $H_0$ to be the operator which measures the total occupation of the first mode across the $t$ copies, minus $t/2$ (i.e., in the standard Jordan-Wigner encoding,  $(-1/2)\sum_{j=1}^t Z_1^{(j)}$, where $Z_1^{(j)}$ is the Pauli $Z$ operator on the first qubit of the $j$\textsuperscript{th} copy); this choice   leads to these calculations being relatively straightforward.\\

After having used Theorem~\ref{thm:main} to see that we require only a polynomial number of layers, it remains to be established that each layer can itself be implemented efficiently; to do this we need to follow along the circuit of Figure~\ref{fig:round} and make sure that no components cause trouble. First, our choice of filter turns out to make implementing $C$ and $R(\xi)$ relatively straightforward. Indeed, the eigenvectors of $d\pi_{\lm}(H_0)$, which is simply counting the occupancy of the first mode, are simply computational basis states, whose eigenvalues can be obtained by a simple counting circuit. The only potential difficulty in the implementation of the controlled single-qubit rotation gate $R(\xi)$ is the  dependence of its angle on  $Z_\lm$, which  involves a trace over a space of dimension $\mco(\exp(n))$, and so could in principle fail to be easy to calculate. We however find a simple closed expression for it, which can be evaluated in a one-time classical calculation done in preprocessing. Less easily,  there are admittedly some subtleties relating to the implementation of the ``inverse QFT'', which we have been using to denote the preparation of the formal infinite sum $\int_g\ket g$ on the group algebra register. Obviously this needs to be discretised somehow; doing so efficiently   is the subject matter of Appendix~\ref{sec:finite}.  Modulo that technical analysis, however, these  considerations show that each layer can itself be implemented in time ${\rm poly}(n,t)$, which concludes the proof.

\section{Efficient implementation of Keyl's measurement}\label{sec:km}
Our second application is to the so-called Keyl measurement~\cite{keyl2006quantum}, which takes a natural representation theoretic perspective on estimating properties of a $d$-dimensional (possibly mixed) state $\rho$ given $t$ identical copies. To see it, recall that by   the usual Schur-Weyl decomposition, one has $(\mbc^d)^{\otimes t}\cong\bigoplus_{\lm}V_\lm\ot W_\lm$, where $\lm$ denotes integer partitions of $t$  of   length at most $d$, and $V_\lm$ and $ W_\lm$ correspond respectively to irreps of $\mathbf{U}(d)$ and $S_t$. With respect to that decomposition, $\rho\tt$ takes the form $\rho\tt=\bigoplus_\lm c_\lm \pi_\lm(\rho)\ot\id_{W_\lm} $, where $c_\lm$ is a normalisation constant related to the so-called Schur polynomial, and the trivial action on the symmetric group register corresponds to the fact that $\rho\tt$ is invariant under the natural action of that group. The Keyl measurement is then a two-step procedure: one begins by measuring the irrep label $\lm$, and, having thus collapsed the state to $\propto \pi_\lm(\rho)\ot\id_{W_\lm}$ for the measured $\lm$, ignore the symmetric group register and performs the natural covariant POVM on $V_\lm$, with effects given by $D_\lm \pi_{\lambda}(U) \sketbra{v^{(\lambda)}}{v^{(\lambda)}} \pi_{\lambda}(U)^\dagger dU$.
The first step is well-known, being implementable by standard weak Schur sampling~\cite{bacon2006efficient,childs2007weak,keyl2005estimating,keyl2006quantum,visnevskyi2026robustness}, but the second step, i.e.\ the POVM on $V_{\lambda}$, is generally not known to be tractable (although there exist implementations for some specific values of $\lm$~\cite{yoshida2026optimal}). Happily, this second step is exactly the setup we have described in the previous sections: the target POVM on $V_\lm$ is just the one-copy PGM coming from acting on the highest weight state $v_\lm$ %\vv{So which notation should we stick to?} 
with $\pi_\lm(U)$ for $U$ distributed Haar randomly on $\mathbf{U}(d)$. Applying Theorem~\ref{thm:main}, we find

\begin{restatable}{thm}{thmkeyl}\label{thm:keyl}
    The Keyl measurement on an arbitrary irrep $\lm$ appearing in $(\mbc^d)^{\otimes t}$ can be $\eta$-approximated in depth ${\rm poly}(d,t,\log(1/\eta))$. In particular, our construction needs   $L\in\mco(d(t+d^2)^2  [d^2+t\log d+\log(1/\eta)  ])$ layers. 
\end{restatable}

We emphasise that the scaling is, in general, logarithmic in the dimension of the largest $\mathbf{U}(d)$-irreps  which can appear; for example, consider the partition $\lm=(d-1,d-2, \ldots ,1,0)$, for which the Weyl dimension formula (see Appendix~\ref{sec:la})   gives $\dim V_\lm=2^t$. Indeed, it is the exponential size of these worst-case irreps that has previously precluded a computationally efficient implementation of Keyl's measurement. As in the case of the previous application, Theorem~\ref{thm:keyl} comes about as a result of a two-step process: calculating (for some given choice of filter) the terms in Eq.~\eqref{eq:gamma} so as to get a bound on the number of layers using Theorem~\ref{thm:main}, and then verifying that each individual layer can be implemented in polynomial time. In our proof of Theorem~\ref{thm:keyl}  we take the filter to be the Weyl vector $\varrho$, which acts on $\mbc^d$ as the diagonal (in the computational basis) matrix $\varrho={\rm diag}((d-1)/2,(d-3)/2, \ldots, -(d-1)/2)$. On $(\mbc^d)\tt$ it acts in the usual way via a sum of generators, so that its eigenvectors are given by ($t$-tuples of) computational basis states, with eigenvalues given by the sum of the eigenvalues of the individual computational basis states in the $t$-fold tensor product. The unitary matrix $C$ of Figure~\ref{fig:round} is then easy to implement, requiring only circuits which reversibly add these half-integral values into a register thereby containing the total eigenvalue. The calculation of $Z_\lm$ required for the rotation gate $R(\xi)$ is likewise straightforward; in fact, the general machinery of semisimple Lie algebras allows us to   obtain a closed-form expression valid whenever the filter is given by the Weyl vector, regardless of the group or irrep (see Lemma~\ref{lem:lemrhoz}). Finally, there remains the problem of efficiently discretising the infinite group register $\mbc[\mathbf{U}(d)]$; we postpone these technical details to Appendix~\ref{sec:finite}.

\section{Discussion}\label{sec:disc}
The resources required to solve problems in quantum information theory often fall neatly enough  along several orthogonal axes; in particular, in quantum learning theory one is in general interested in both the sample and computational complexity of solving a given task. Our results have promoted several algorithms known to be sample-optimal to being also computationally efficient. In the case of the tomography of pure fermionic Gaussian states this gives to our knowledge the first algorithm which is both sample-optimal and computationally efficient; in the case of mixed state tomography for general $\rho$ (the headline application of our efficient Keyl measurement) we are preceded by the seminal work of Ref.~\cite{pelecanos2025mixed}, whose random purification channel approach gave the first such efficient algorithm.  \\

Throughout the discussion so far we have been assuming access to a ``group algebra register'' $\mbc[G]$, which is a vector space with an orthonormal basis parametrised by the elements $g\in G$. While this  appears naturally and often in quantum information theory for the case of finite $G$, it is of course not a realistic thing to assume access to in our present Lie group setting (for which the elements of $G$ are uncountably infinite). We show in Appendix~\ref{sec:finite}, however, that this obstacle can be overcome relatively directly. In particular, we find that we can  simulate the POVM with elements given by $K_g\ad K_g dg$ using a finite sum of group elements, instead of the formal $\int_{g\sim\mu_G} \ket{g}$ which we were imagining to constitute the state of the top register in Figure~\ref{fig:round}. This requires exploiting the structure theory of semisimple Lie algebras, which can (in a certain sense) be thought of as a collection of interacting copies of $\mfsu(2)$~\cite{fulton1991representation}; this leads to an iterative  formula for the Haar measure on the corresponding group given (essentially) by sequentially sampling from such copies~\cite{muger2025integral}. By using the theory of orthogonal polynomials we can then discretise these integrals to a resolution at which our required applications (such as setting up a sum that ``behaves like'' $\int_{g\sim\mu_G} \ket{g}$) can be realised exactly. We anticipate that such techniques may be useful to extend other results in quantum computation from finite to infinite groups.\\

More generally, it would of course be interesting to spend further effort investigating whether similar techniques to the ones developed here may   be used to make efficient additional protocols in quantum information theory. In fact, even within our chosen examples it is not obvious that there is no room for further improvements in gate complexity; indeed, while the filters we have chosen are in a certain sense ``natural'', it may be   that certain unnatural filters lead to more efficient   circuits. 

\section*{Acknowledgements}
MW and ML acknowledge support by the Laboratory Directed Research and Development (LDRD) program of Los Alamos National Laboratory (LANL) under project number 20260043DR, and by LANL's ASC Beyond Moore's Law project. This work was also supported by the Quantum Science Center, a National Quantum Information Science Research Center of the U.S. Department of
Energy. DG acknowledges support by NWO grant NGF.1623.23.025 (“Qudits in theory and experiment”). DG would like to thank the Isaac Newton Institute for Mathematical Sciences, Cambridge, for support and hospitality during the programme "Mathematics of many-body entanglement", where work on this paper was undertaken. This work was supported by EPSRC grant EP/Z000580/1. VV would like to thank the Los Alamos National Laboratory for support and hospitality at the LANL Quantum Computing Summer School 2026. \\ 

The technical details of the proofs of our results were largely developed by the combined efforts of GPT-6.2 Astra and Claude Opus 5.5. All AI-generated results were verified by the authors, and variously rewritten in order to meet our standards of clarity.

\bibliography{quantum}

\appendix

\clearpage
\newpage

\section{Lie groups and algebras}\label{sec:la}
For completeness,  in this appendix we briefly review the aspects of the theory of (semisimple) Lie  groups and algebras that are needed to understand the constructions in the main text. Good references that cover all this include~\cite{fulton1991representation,humphreys2012introduction,knapp2013lie,helgason1979differential}. A \emph{compact Lie group} $G$ is a group that is also a compact smooth manifold. We will consider only Lie groups whose elements are matrices. The \emph{Lie algebra} $\g$ is the set of matrices $X$ with $e^{tX}\in G$ for all $t\in\mathbb R$; when $G$ is a subgroup of the unitary group (which we will always assume) these are anti-Hermitian. 
The group acts on its Lie algebra by conjugation, the \emph{adjoint action} $\Ad_gH=gHg^{-1}$. We will fix  an inner product $(\cdot,\cdot)$ on $i\g$ that is Ad-invariant, i.e. $(\Ad_gH,\Ad_gK)=(H,K)$. For example, for $\mathbf{SU}(d)$ one can take $(H,K)=\tr(HK)$. In general, averaging any inner product over $G$ produces an invariant such  inner product. We can always decompose the Lie algebra  as
$\g=\mathfrak z\oplus\g_1\oplus\cdots\oplus\g_k$, where $\mathfrak z$ is abelian, and the $\g_j$ are so-called  simple ideals. A simple ideal is a non-abelian subalgebra closed under commutators with  $\g$, i.e. $[\g,\g_j]=\g_j$, that furthermore   has no smaller nontrivial ideals. One says that $G$   is semisimple if $\mathfrak z=0$. Given a representation  $\pi$ of $G$, one obtains a representation  $d\pi$ of its Lie algebra by  differentiating, $d\pi(X) = (d/dt)\pi(e^{tX})\rvert_{t=0}$, $d\pi(iX)=i\,d\pi(X)$. \\

Next, we call a maximal connected commutative subgroup $T\subseteq G$, a \textit{maximal torus},   and   write $\mfa=i\mathfrak t$ for its Hermitian generators. For example, for $\mathbf{SU}(d)$, $T$ is the set of  diagonal unitaries and $\mfa$ is the vector space of real traceless diagonal matrices.  Since the elements of $\mfa$ commute, in any representation the matrices $d\pi(a)$ for  $a\in\mfa$ can be diagonalised simultaneously. So $V$ splits into joint eigenspaces $V(\mu)$, on which $d\pi(a)$ acts as the number $\mu(a)$. We call the (linear) function $\mu$  a weight, write $m_\mu=\dim V(\mu)$ for its multiplicity, and call   vectors in $V(\mu)$ weight vectors. Using the inner product we identify each weight with a vector of $\mfa$, writing $\mu(a)=(\mu,a)$; this is like the usual isomorphism between a vector space and its dual. For a representation $\pi_\kappa$ and $a\in\mfa$ we introduce the character
\begin{equation}\label{eq:char}
 \chi_\kappa(a)=\tr e^{2d\pi_\kappa(a)}=\sum_\mu m^{(\kappa)}_\mu e^{2\mu(a)} .
\end{equation}
To see that the right hand side holds (with $m^{(\kappa)}_\mu$ the multiplicity of the weight $\mu$ in the irrep $\kappa$) one can evaluate the trace in a basis of weight vectors. A particularly useful set of weights (which we call roots) comes from those obtained when the Lie algebra acts on itself (in the adjoint representation). That is, let $\mfa$ act by commutators on the complexified Lie algebra $\g_\mbc=\g\oplus i\g$. Under the (commuting!) maps $[a,\cdot\,]$, $\g_\mbc$ splits into $\mfa_\mbc$ and one-dimensional root spaces $\mbc E_\beta$, with $[a,E_\beta]=\beta(a)E_\beta$. The nonzero linear functions $\beta$ that occur are the roots. For $\mathbf{SU}(d)$, the matrix units $E_{ij}$ ($i\ne j$) satisfy $[a,E_{ij}]=(a_i-a_j)E_{ij}$, so the roots are $\varepsilon_i-\varepsilon_j$.  One can think of root vectors as ``ladder operators''; indeed, if $v\in V(\mu)$, then
$d\pi(E_\beta)v\in V(\mu+\beta)$, since
\begin{equation*} d\pi(a)\,d\pi(E_\beta)v=d\pi(E_\beta)\,d\pi(a)v+d\pi([a,E_\beta])v=(\mu(a)+\beta(a))\,d\pi(E_\beta)v .
\end{equation*}
This is a generalisation of the familiar raising and lowering operators of $\mathbf{SU}(2)$. 
Next, we pick\footnote{This choice is basically arbitrary, we just have to make sure that it's not perpendicular to any of the (finitely many) roots, which we can clearly always ensure} an $a_0\in\mfa$ on which no root vanishes (this is the property of being \textit{regular}), and call $\beta$ positive if $\beta(a_0)>0$; writing $\beta>0$, and let $\Phi^+$ be the set of positive roots. The \textit{Weyl vector} $\varrho=\tfrac{1}{2}\sum_{\a>0}\a$ is half the sum of the positive roots.  We call the positive roots the raising operators, and the $E_{-\beta}=E_\beta^\dagger$ the lowering operators. We will normalise these vectors such that $(E_{\beta},E_{-\beta})=2/(\b,\b)$. For each $\beta>0$, the operators $E_\beta$, $E_{-\beta}$ and their commutator (remarkably) span  a copy of $\mfsu(2)$. In particular, $[E_\beta,E_{-\beta}]\in\mfa$ acts as $2(\mu,\beta)/(\beta,\beta)$, which by the theory of  $\mfsu(2)$ representations is an integer.  The \emph{simple roots} $\alpha_1,\ldots,\alpha_r$ are the positive roots that are not sums of two positive roots. For $i\neq j$ they satisfy $(\a_i,\a_j)\leq 0$.  When $G$ is semisimple they form a basis of $\mfa$, and every positive root is a combination of them with non-negative integer coefficients. Finally, it is also useful to introduce the \textit{coroots}, which are defined relative to a root as\footnote{Strictly speaking the coroots live in the dual space to the roots, i.e. the Lie algebra itself, but having fixed an inner product it's all the same really. Somewhat pedantically, we will use angle brackets for the pairing between a root and a coroot, and regular brackets for the pairing between two roots} $\b^\vee=2\b/(\b,\b)$.   \\

We will also make use of the so-called  Weyl group $W$, which is the group of (orthogonal) maps of $\mfa$ generated by the reflections $s_\beta(\mu)=\mu-\langle\mu,\beta^\vee\rangle\beta$. Each $w\in W$ is realised inside $G$ in the sense that there is an $n_w\in G$ with $\Ad_{n_w}a=wa$ for all $a\in\mfa$ (which implies $\chi_\kappa(wa)=\chi_\kappa(a)$); one can also from this see for example that  $\pi(n_w)$ maps $V(\mu)$ onto $V(w\mu)$, so that multiplicities are 
Weyl invariant, $m_{w\mu}^{(\kappa)}=m_{\mu}^{(\kappa)}$. We will write $\varepsilon(w):=\det w\in\{\pm 1\}$.  Next, the closed positive chamber is
$\mfa_+=\{a\in\mfa:\alpha_i(a)\ge0\text{ for all }i\}$. Every $a\in\mfa$ has a (unique) Weyl conjugate in $\mfa_+$. A weight $\mu$ is said to be \textit{dominant} if $\langle\mu,\alpha_i^\vee\rangle\ge0$ for all $i$, i.e. if it lies in $\mfa_+$. A weight $\mu$ is \textit{integral} if $\langle\mu,\alpha_i^\vee\rangle\in\mbz$ for all $i$. \\

In general, the   irreducible representations of a (semisimple) Lie algebra are classified by their  highest weights. Specifically, every irrep contains  a unique (up to phase) unit vector $v_\kappa$ that is killed by all the raising operators. It is a weight vector, of weight $\kappa$ (the ``highest weight''), which is dominant and integral. Also:
\begin{enumerate}[(a)]
\item every weight $\mu$  is such that $\kappa-\mu$ is equal to a non-negative integer combination of simple roots;
\item the irrep is spanned by the vectors $f_{i_1}f_{i_2}\cdots f_{i_k}v_\kappa$ obtained by applying   simple lowering operators;
\item two irreps are isomorphic exactly when they
  have the same highest weight
\end{enumerate}

Next, the complexification $G_\mbc$ of $G$ is the group generated by the exponentials $e^Z$ with $Z\in\g_\mbc$; for $\mathbf{SU}(d)$ it is
$\mathbf{SL}(d,\mbc)$. Every representation extends to it by $\pi(e^Z)=e^{d\pi(Z)}$. For $H\in i\g$ the operator $\pi(e^H)=e^{d\pi(H)}$ is positive but generally not unitary; the filters of
this paper are such things.  Every $B\in G_\mbc$ can be written $B=k_1e^ak_2^{-1}$ with $k_1,k_2\in G$ and a unique $a\in\mfa_+$; this is the so-called KAK decomposition. For $\mathrm{SL}(d,\mbc)$ this
is simply the familiar singular value decomposition.
A second decomposition that will be useful to us is the Iwasawa decomposition; to see it, let $N$ be the group generated by the exponentials of raising operators. Then the statement is that every $B\in G_\mbc$ can be written (uniquely) as $B=k\,e^{A(B)}n$ with $k\in G$, $A(B)\in\mfa$ and $n\in N$. For $\mathbf{SL}(d,\mbc)$ this gives the QR decomposition. Since raising operators kill $v_\kappa$, $n$ fixes $v_\kappa$, and therefore
\begin{equation}\label{eq:iwasawa}
 \|\pi_\kappa(B)v_\kappa\|^2=\|\pi_\kappa(k)e^{d\pi_\kappa(A)}v_\kappa\|^2
 =e^{2\kappa(A)} .
\end{equation}
Let us now state a sequence of formulae due to Weyl. First up is Weyl's character formula, which for   a dominant integral $\kappa$ and a regular $a\in\mfa$,  reads
\begin{equation}\label{eq:weyl}
 \chi_\kappa(a)=\frac{\sum_{w\in W}\varepsilon(w)\,e^{2(w(\kappa+\varrho),a)}}{\sum_{w\in W}\varepsilon(w)\,e^{2(w\varrho,a)}}.
\end{equation}
Second  is Weyl's denominator formula,
\begin{equation}\label{eq:weyldom}
 \sum_{w\in W}\varepsilon(w)\,e^{2(w\varrho,a)}=\prod_{\beta>0}\bigl(e^{\beta(a)}-e^{-\beta(a)}\bigr),
\end{equation}
 which  shows \textit{en passant} that the denominator in  Eq.~\eqref{eq:weyl} does not vanish for regular $a$. Third is Weyl's dimension formula,
\begin{equation}\label{eq:dim}
 D_\kappa=\prod_{\beta>0}\frac{(\kappa+\varrho,\beta)}{(\varrho,\beta)}
 =\prod_{\beta>0}\frac{\langle\kappa+\varrho,\beta^\vee\rangle}{\langle\varrho,\beta^\vee\rangle}.
\end{equation}
Now, for $a\in i\g$ and $z\in\mfa$ we define the  orbital integral $I_a(z)=\int_G\exp\bigl(2(z,\Ad_ga)\bigr)\,dg $. The Harish-Chandra integral formula then states (for regular $a,z\in\mfa$) 
\begin{equation}\label{eq:hc}
 I_a(z)=\frac{p(\varrho)}{p(z)\,p(2a)}\sum_{w\in W}\varepsilon(w)\,e^{2(wz,a)},
\end{equation}
where $p(z)=\prod_{\beta>0}(z,\beta)$. 
Taking the ratio of  Eq.~\eqref{eq:hc} at $z=\kappa+\varrho$ and at $z=\varrho$, the prefactors contribute $p(\varrho)/p(\kappa+\varrho)=1/D_\kappa$ by  Eq.~\eqref{eq:dim}, and the alternating sums contribute $\chi_\kappa(a)$ by  Eq.~\eqref{eq:weyl}, so that:
\begin{equation}\label{eq:normchar}
 \frac{\chi_\kappa(a)}{D_\kappa}=\frac{I_a(\kappa+\varrho)}{I_a(\varrho)};
\end{equation}
this will turn out to be a key formula for us.
Finally, we introduce \textit{spherical functions}, which are going to enable us to  evaluate ``characters'' at weights that are not integral. For a real dominant $\kappa\in\mfa$ and $B\in G_\mbc$
define, with $A$ its Iwasawa coordinate, 
\begin{equation*}
 \Phi_\kappa(B)=\int_Ge^{2\kappa(A(Bh))}\,dh .
\end{equation*}
 We will need three properties:
\begin{itemize}[]
\item $\Phi_\kappa>0$  is invariant under $G$ on both sides, 
\begin{equation}\label{eq:inv}
\Phi_\kappa(k_1e^ak_2^{-1})=\Phi_\kappa(e^a)
\end{equation}
\item The product formula (for $B,C\in G_\mbc$),
  \begin{equation}\label{eq:product}
   \int_G\Phi_\kappa(BgC)\,dg=\Phi_\kappa(B)\,\Phi_\kappa(C)
  \end{equation}
\item For all $a\in\mfa$ 
  \begin{equation}\label{eq:spherical-value}
   \Phi_\kappa(e^a)=\frac{I_a(\kappa+\varrho)}{I_a(\varrho)}.
  \end{equation}
\end{itemize}
When  $\kappa$ is integral this final property follows from what we already have, as by  Eq.~\eqref{eq:iwasawa},
  \begin{equation*}
   e^{2\kappa(A(e^ah))}=\|\pi_\kappa(e^ah)v_\kappa\|^2=\langle v_\kappa|\pi_\kappa(h)^\dagger e^{2d\pi_\kappa(a)}\pi_\kappa(h)|v_\kappa\rangle , 
  \end{equation*}
whence averaging over $h$ by Schur's Lemma combined with  Eq.~\eqref{eq:normchar} gives  Eq.~\eqref{eq:spherical-value}.

\section{Proof of Theorem 1}
\noindent
In this appendix we build up to the proof of   Theorem~\ref{thm:main}. 
First of all, let us choose our filter to be   in the Cartan subalgebra. Our first application of the theory of Appendix~\ref{sec:la} is to see that we can write our normalisation constant $Z_\kappa$ as
\begin{equation}\label{eq:Zorbital}
 Z_\kappa=\frac{\chi_\kappa(sH_0)}{D_\kappa}=\frac{I_{sH_0}(\kappa+\varrho)}{I_{sH_0}(\varrho)}.
\end{equation}
Recalling that for a sequence $\boldsymbol{g}=(g_1,\ldots,g_L)$ of filters we write $M=F_{g_L}\cdots F_{g_1} =k_L\exp(a(\boldsymbol{g}))\,k_R^{-1} \in G_{\mathbb C}$, we can also use the theory of Appendix~\ref{sec:la} to obtain some further convenient technical lemmas (proved in Appendix~\ref{sec:fm}):

\begin{restatable}{lem}{lemavg}\label{lem:avg}
 For every dominant integral $\kappa$ we have
  $\int\chi_\kappa(a(\boldsymbol{g}))\,d\boldsymbol{g}=D_\kappa Z_\kappa^L$ and (for every $\kappa$, not necessarily integral) 
  $\int\Phi_\kappa(M)\,d\boldsymbol{g}=Z_\kappa^L$.
\end{restatable}

\noindent
Next, and recalling that we use $\mcs$ denote the set of simple roots that have a positive inner product with $\lm$:

\begin{restatable}{lem}{lemgap}\label{lem:gap}
For $\alpha\in\mcs $ and $0\le t\le1$ and $c_s=4s^2e^{-2/5}\min_j(\|(H_0)_j\|^2/\dim\mathfrak g_j)$, we have
\[
 \log\frac{Z_\lambda}{Z_{\lambda-t\alpha}}\ \ge\
 c_s\Bigl[t(\lambda,\alpha)+\tfrac12t(1-t)\|\alpha\|^2\Bigr] .
\]
In particular the left side is at least $\Gamma/38$ for $t=1$ and at least
$\Gamma/76$ for $t=\frac12$.
\end{restatable}

\noindent
Finally, we will need two more technical statements about weights and characters:

\begin{restatable}{lem}{lemdims}\label{lem:dims}
Let $\nu,\sigma$ be dominant integral. Then:
\begin{enumerate}[(a)]
\item $\chi_\nu(a)e^{2\sigma(a)}\le\chi_{\nu+\sigma}(a)$ for all $a\in\mfa$, and
  $D_\nu\le D_{\nu+\sigma}\le D_\nu D_\sigma$.
\item If $\langle\nu,\alpha^\vee\rangle\ge1$ for a simple root $\alpha$, then
  $2\nu-\alpha$ is dominant and $D_{2\nu-\alpha}\le D_\nu^2$.
\end{enumerate}
\end{restatable}

\noindent
We have now assembled the pieces required to attack Theorem~\ref{thm:main} directly; we recall it to state:
\thmmain*
\begin{proof}
We begin with the statement for generic $\lm$. Fix a weight basis of $V_\lambda$ containing $v_\lambda$. To each other basis vector, of weight $\mu$, write $\lambda-\mu=\sum_i n_i\alpha_i$ with $n_i\ge 0$.
At least one index $i$ satisfies both $n_i>0$ and $\alpha_i\in\mcs $; indeed, the weight space of $\mu$ is spanned by words in the simple lowering operators applied to $v_\lambda$. In any nonzero such word, the rightmost operator $f_i$ satisfies $f_i v_\lambda\ne 0$; this (let us see) implies that  $\alpha_i\in\mcs $. Indeed, consider the copy of $\mfsl_2$ corresponding to the root $\a_i$, given by a raising operator $e_i$, a  lowering operator $f_i$, and the element $\a_i^\vee\in\mfh$. Because (by assumption) $f_i v_\lambda\ne 0$, the eigenvalue of $\a_i^\vee$ on $v_\lm$ also cannot be zero, as that would imply that the $\mfsl_2$ irrep given by acting repeatedly with $f_i$ on $v_\lm$ is trivial  (and it isn't). So we have $0\neq d\pi_\lm(\a_i^\vee)v_\lm = \lm(\a_i^\vee)v_\lm = \langle\lm,\a_i^\vee\rangle v_\lm$. Combined with $\langle\lm,\a_i^\vee\rangle \geq 0$ (true for any simple coroot) we conclude $\langle\lm,\a_i^\vee\rangle > 0$, so that $\a_i\in\mcs$. This means that we can find an $\a\in\mcs$ such that $\lambda-\alpha-\mu\in\sum_i\mathbb Z_{\ge0}\alpha_i$. For such an $\a$, let us also write  $\kappa_\alpha=\lambda-\alpha/2$. This new  weight turns out to be dominant (meaning, recall, non-negative inner product with any simple coroot). Indeed, for the coroot $\a^\vee$ itself we have $\langle\kappa_\alpha,\alpha^\vee\rangle=\langle\lambda,\alpha^\vee\rangle-\langle\a/2,\alpha^\vee\rangle=\langle\lambda,\alpha^\vee\rangle-1\ge0$ (because $\lm$ is integral, so that combined with $\langle\lm,\a_i^\vee\rangle > 0$, we conclude $\langle\lm,\a_i^\vee\rangle \geq 1$); for a different coroot $\b$ we have  $\langle\kappa_\alpha,\b^\vee\rangle=\langle\lambda,\b^\vee\rangle-\langle\a/2,\b^\vee\rangle\ge0$ because $\lm$ is dominant and $(\a,\b)\leq 0$ for distinct simple roots\footnote{\,``The angle between simple roots is never acute'', if you like}. Also $\lambda-\alpha\le\kappa_\alpha$ on $\mfa_+$.
Now,  by Eq.~\eqref{eq:spherical-value}, the identity $I_a(z)=I_{a/2}(2z)$, and then Eq.~\eqref{eq:normchar} twice, we have for $a\in\mfa_+$
\begin{align}
\Phi_{\kappa_\alpha}(e^a) =\frac{I_{a/2}(2\kappa_\alpha+2\varrho)/I_{a/2}(\varrho)}{I_{a/2}(2\varrho)/I_{a/2}(\varrho)}&=\frac{\chi_{2\kappa_\alpha+\varrho}(a/2)/D_{2\kappa_\alpha+\varrho}}{\chi_\varrho(a/2)/D_\varrho}\nonumber\\
&=\frac{\sum_\mu m_\mu^{(2\kappa_\alpha+\varrho)} e^{\mu(a)}/D_{2\kappa_\alpha+\varrho}}{\sum_\mu m_\mu^{(\varrho)} e^{\mu(a)}/D_\varrho}\label{eq:sum}\\
&\geq\frac{ e^{(2\kappa_\alpha+\varrho)(a)}/D_{2\kappa_\alpha+\varrho}}{D_\varrho  e^{\varrho(a)}/D_\varrho}\nonumber\\
 &= \frac{e^{2\kappa_\alpha(a)}}{D_{2\kappa_\alpha+\varrho}},\nonumber
\end{align}
where we have used a few things. First,  $2\kappa_\alpha+\varrho=(2\lambda-\alpha)+\varrho$ is dominant integral (dominant because $\kappa$ and $\varrho$ are, integral because $\lm,\,\a$ and $\varrho$ are), so it gives an irrep in which we can evaluate the character. Next, the sum in   the numerator of Eq.~\eqref{eq:sum} is at least its highest-weight term $e^{(2\kappa_\alpha+\varrho)(a)}$, and the terms in the sum in the denominator are at most  $e^{\varrho(a)}$. Next, by  Lemma~\ref{lem:dims}(a) and (b), we have
$D_{2\kappa_\alpha+\varrho}=D_{(2\lm-\alpha)+\varrho}\le D_{2\lambda-\alpha}D_\varrho\le D_\varrho D_\lambda^2$, where it is easy to check that the various hypotheses of Lemma~\ref{lem:dims} hold.
Hence each of the $D_\lambda-1$ terms of $\chi_\lambda(a)-e^{2\lambda(a)}$ (i.e. after cancelling out the $e^{2\lambda(a)}$ in the expansion of the trace) satisfies (if $a$ is the central KAK coordinate of $M$) $e^{2\mu(a)}\le e^{2\kappa_\alpha(a)}\le D_\varrho D_\lambda^2\,\Phi_{\kappa_\alpha}(M)$,  using Eq.~\eqref{eq:inv}. Integrating using Lemma~\ref{lem:avg} and the fact that $\kappa_\a=\lm-\a/2$ for some $\a$ then gives  
\begin{equation}\label{eq:allweights}
 r_L= Z_\lambda^{-L} D_\lambda^{-1}\int  [\chi_\lambda(a)-e^{2\lambda(a)}]  \le  D_\varrho D_\lambda^2\max_{\alpha\in\mcs }\bigg(\frac{Z_{\lambda-\alpha/2}}{Z_\lambda}\bigg)^L
 \le D_\varrho D_\lambda^2\,e^{-\Gamma L/76},
\end{equation}
by Lemma~\ref{lem:gap} with $t=1/2$.\\

We now come to the  bound in the special case that $\lambda=T\omega$ with $T\ge2$. We put $\lambda_0=(T-2)\omega$, and note $\mcs (\lambda)=\mcs (\omega)=\mcs (2\omega)$ (having or not a strictly positive inner product with a given vector being a property invariant under multiplying that vector by a positive number). It is useful to peel off two copies, considering the decomposition $V_\lambda=\operatorname{span}\{v_x^{\otimes T}\}\subseteq V_{\lambda_0}\otimes V_{2\omega}$, with respect to which we let $Q=\id_{V_{\lambda_0}}\otimes(\id_{V_{2\om}}- \ketbra{v_\omega}^{\otimes2})$.
Notice that the kernel of $Q$ is exactly $\mbc v_\lambda$, because every vector in $V_\lambda$ is symmetric under permutations of the $T$ copies (and evidently the last two copies need to both be exactly $\ket{v_\om}$ in order to be in $\ker Q$, so by permutation symmetry all the copies must be exactly $\ket{v_\om}$). As $Q$ also evidently commutes with the action of the Cartan subalgebra, it preserves weights. So,  it  maps each weight space of $V_\lambda$ (other than the top one) injectively into $V_{\lambda_0}\otimes(V_{2\omega}\ominus\mbc v_\omega^{\otimes2})$ (where ``direct subtraction'' means taking that vector out of the vector space). Writing $W=V_{2\omega}\ominus\mbc v_\omega^{\otimes2}$  we then have
\begin{align*}
   \chi_\lambda(a)-e^{2\lambda(a)}=\sum_{\mu\neq \lm}m_{\mu}^{(\lm)}e^{2\mu(a)} \leq \sum_{\mu }m_{\mu}^{(\lm_0 \otimes W)}e^{2\mu(a)} =\chi_{\lambda_0\otimes W}(a)&=\chi_{\lambda_0}(a)\chi_{ W}(a)\\
   &=\chi_{\lambda_0}(a)\sum_{\mu\neq 2\om} e^{2\mu(a)}\\
   &\le\sum_{\alpha\in\mcs }n_\alpha\,\chi_{\lambda_0}(a)e^{2(2\omega-\alpha)(a)}\\
   &\le\sum_{\alpha\in\mcs }n_\alpha\,\chi_{\lambda-\alpha}(a),
\end{align*}
for $a\in\mfa_+$. The penultimate step uses that every weight $\mu\ne2\om$ of $V_{2\om}$ satisfies $2\om-\alpha-\mu\in\sum_i\mathbb Z_{\ge0}\alpha_i$ for some $\alpha\in\mcs $, so that  $e^{2\mu(a)}\le e^{2(2\om-\alpha)(a)}$ for $a\in\mfa_+$ (note that $\sum_\alpha n_\alpha=D_{2\omega}-1$).  The last step uses Lemma~\ref{lem:dims}(a) with $\sigma=2\omega-\alpha$, which is dominant since $\langle2\omega,\alpha^\vee\rangle\ge2$. Integrating with the help of Lemma~\ref{lem:avg} we then get
\begin{equation*}
r_L\le(D_{2\omega}-1)\max_\alpha\frac{D_{\lambda-\alpha}}{D_\lambda}\Bigl(\frac{Z_{\lambda-\alpha}}{Z_\lambda}\Bigr)^L .
\end{equation*}
By Lemma~\ref{lem:dims},
$D_{\lambda-\alpha}\le D_{\lambda_0}D_{2\omega-\alpha}\le D_\lambda D_\omega^2$ and $D_{2\omega}\le D_\omega^2$, and  finally, by Lemma~\ref{lem:gap} with $t=1$,
\begin{equation}\label{eq:twocopy}
 r_L\le D_\omega^4\,e^{-\Gamma L/38}.
\end{equation}
At this point the bounds of  Eq.~\eqref{eq:allweights} and Eq.~\eqref{eq:twocopy} (together with the fact that Eq.~\eqref{eq:dim} immediately gives $D_\varrho=2^{|\Phi^+|}$) combine with Lemma~\ref{lem:close} to yield the statement of the theorem.

\end{proof}

\section{Details of applications}\label{sec:app}

\noindent
In this appendix we perform the calculations required to establish Theorems~\ref{thm:ferm} and~\ref{thm:keyl}. 

\thmferm*
\begin{proof}
All we really need to do here is to pick a filter $H_0$,   evaluate the terms of Eq.~\eqref{eq:gamma}, and apply Theorem~\ref{thm:main}. Let us begin by recalling the setup of  pure fermionic Gaussian states.  
We introduce a set of  \textit{Majorana operators} $\gamma_1,\ldots,\gamma_{2n}$, whose products $\gamma_i\gamma_j$ span the simple Lie algebra $\mfg=\mathfrak{so}(2n)$, with $\dim\mfg=n(2n-1)$. These Majoranas satisfy $i\gamma_{2j-1}\gamma_{2j}=2N_j-1$, with $N_j$ the occupation of mode $j$; we will take these number operators to span the Cartan subalgebra. More formally, in the defining representation of $\mfso(2n)$, we write $L_{pq}= \ketbra{p}{q}-\ketbra{q}{p}$, and take the inner product $(a,b)=\frac12\tr[ab]$ (so that the $iL_{pq}$ are orthonormal, $(iL_{pq},iL_{pq})=-1/2\tr[(\ketbra{p}{q}-\ketbra{q}{p})^2]=1$). The (pairwise products of the) Majoranas then span an isomorphic copy of the defining representation of $\mfso(2n)$, via $\gamma_p\gamma_q/2 \leftrightarrow L_{pq}$. With $e_i$ the functional that extracts the coefficient of $H_i$ from a general element of the Cartan, the simple roots are~\cite{fulton1991representation} $e_i-e_{i+1}$ for $i<n$, together with $e_{n-1}+e_n$ (all with $\lvert\alpha\rvert^2=2$); the positive roots are $e_i\pm e_j$ for $i<j$, so  $\varrho=(n-1,n-2,\ldots,1,0)$. \\

Now, our target representation has highest weight $\om=\frac12(1,\ldots,1,\pm1)$ and $D_\om=2^{n-1}$, with the final $\pm 1$ determining the parity of the spinor. This representation is realised as (taking, for example, the even case) the orbit of the group $G=\mathrm{Spin}(2n)$ of matchgate circuits acting on $\ket{0}\tn\in(\mbc^2)\tn$, with $\ket{0}\tn=\ket{v_\om}$ the highest weight state.  $t$ copies live in $V_\lm$ with $\lm=t\om$. We take the filter $H_0=iL_{12}=e_1$, which as a Pauli string is simply given by $-Z_1/2$, i.e. the occupation number of the first mode minus $1/2$. On the copies, $d\pi_\lm(H_0)$ is the total occupation of mode 1 minus $t/2$. 
Let us now calculate the terms of Eq.~\eqref{eq:gamma}. First, $(H_0,H_0)/\dim\mfg=1/(n(2n-1)) $. 
Next, we need to know the spectral norm of $d\pi_{\lm+\varrho}(H_0)$, where $\lm+\varrho=(\tfrac t2+n-1,\tfrac t2+n-2,\ldots,\tfrac t2+1,\pm\tfrac t2)$. Since $H_0=e_1$ lies in the Cartan subalgebra, $d\pi_\kappa(H_0)$ is diagonal in a basis of weight vectors, with eigenvalue $\mu(H_0)=\mu_1$ on a vector of
weight $\mu$. Now, every weight $\mu$ of $V_{\lm+\varrho}$
satisfies $\mu=\lm+\varrho-\sum_ic_i\alpha_i$ with all $c_i\ge0$. Of all the simple roots, only $\alpha_1=e_1-e_2$ has a nonzero first coordinate (and that coordinate is 1). Hence $(\lm+\varrho)_1-\mu_1=c_1\ge0$, and the largest eigenvalue is $(\lm+\varrho)_1$, attained on $v_{\lm+\varrho}$. A priori the infinity norm could actually come from the smallest eigenvalue though, so let us check that too. Here there is a little trick: let $r=\operatorname{diag}(1,-1,-1,1,1,\ldots,1)\in\mathbf{SO}(2n)$.
Then $rL_{12}r^{\mathsf T}=-L_{12}$, so $\Ad_{ r}H_0=-H_0$ and $\pi_{\lm+\varrho}( r)\,d\pi_{\lm+\varrho}(H_0)\,\pi_{\lm+\varrho}( r)^\dagger
=-d\pi_{\lm+\varrho}(H_0)$, implying that the spectrum of $d\pi_{\lm+\varrho}(H_0)$ is   symmetric about zero, so that from our previous calculation we can conclude
\begin{equation*}
 \bigl\lVert d\pi_{\lm+\varrho}(H_0)\bigr\rVert_\infty
 =(\lm+\varrho)_1=\frac t2+n-1.
\end{equation*}

Finally, $(\lm,e_i-e_{i+1})=0$ for $i\le n-2$. Of the two remaining simple roots, $e_{n-1}\mp e_n$ is orthogonal to $\lm$ and $e_{n-1}\pm e_n$ pairs with it to give $t$. So $\mcs$ is a single root and
$\min_{\alpha\in\mcs}(\lm,\alpha)=t$. In total,
\begin{equation*}
 \Gamma=\frac{4t}{n(2n-1)(t+2n-2)^2}\ \ge\ \frac{2t}{n^2(t+2n)^2}.
\end{equation*}
Since $\lm=t\om$ with $t\ge2$ and $\log D_\om=(n-1)\log2$, the
multi-copy clause of Theorem~\ref{thm:main} now immediately yields the number-of-layers statement of the present theorem.\\

Having seen that we require only a polynomial number of layers, it remains to be established that each layer can itself be implemented efficiently; to do this we need to check a few things. Referring to Figure~\ref{fig:round}, the first things we need to be able to do are set up a uniform superposition of group elements, and then apply their controlled rotation. This requires discussing the details of how we are going to discretise the formal infinite sum $\int_g\ket g$ that   appeared in the preceding analysis, which we defer to Appendix~\ref{sec:finite} and for now take on faith. Next, we need to implement a unitary $C$ which satisfies $C(\ket x\ket 0) = \sum_\xi (\Pi_{\xi}\ket{x})\ket \xi$, where the $\Pi_{\xi}$ are the spectral projectors of our chosen filter, which in this case is   the operator which measures the (total, over all the $t$ copies) occupation of the first mode. That is,  in the standard Jordan-Wigner encoding, $(1/2)\sum_{j=1}^t (1-Z_1^{(j)})$, where $Z_1^{(j)}$ is the Pauli $Z$ operator on the first qubit of the $j$\textsuperscript{th} copy. To calculate these eigenvalues, it is convenient to send the ancilla register to Fourier space. Concretely, let $b = \lceil \log_2(t+1) \rceil$ and $M = 2^b$, and let   $c = \sum_l n_l$ (with $n_l$  the occupation of mode 1 in copy $l$) be some eigenvalue.  We begin by applying a QFT to the $b$-qubit ancilla register, producing $1/\sqrt{M}\sum_y \ket y$. Then, note that if we could coherently prepare $1/\sqrt{M}\sum_y \exp(2\pi i yc/M)\ket y$ (conditioned on the state register being in the $c$ eigenspace), an inverse QFT would leave the ancilla register exactly in the state $\ket c$, as desired. But inserting these phases is easy, as (expanding $y=\sum_k2^k  y_k$ in binary) we have $e^{2\pi i c y/M} = \prod_{l=1}^{t} \prod_{k=0}^{b-1} \exp ( 2\pi i n_l2^k  y_k/M)$, so that we simply need controlled $Z$-rotations by $2\pi 2^k/M$ between the first qubit of the $l$\textsuperscript{th} copy of the state, and the $k$\textsuperscript{th} qubit of the ancilla. We can then, controlled on the register that now successfully contains $c$, readily use $c-t/2$ in our implementation of the rotation gate $R(\xi)$. \\

Finally, there remains the question of whether we can actually calculate the constant $Z_\lm$ which appears in the angle of the rotation gate $R(\xi)$ of Figure~\ref{fig:round} (note that this is a one-time classical calculation done in preprocessing); as  $Z_\lm$ involves a trace over a potentially very large representation, this could in principle fail to be easy. Remarkably, we can however find a simple closed expression for $Z_\lm$:
\begin{restatable}{lem}{lemfermz}\label{lem:lemfermz}
The  constant $Z_{\lm}$ takes, in the $t$-copy fermionic Gaussian setting with our choice of $H_0$, the form
\begin{equation*}
    Z_{t\omega}=\sum_{j=0}^{\lfloor t/2\rfloor}\binom{t}{2j}(\cosh s)^{t-2j}(\sinh s)^{2j}\prod_{k=0}^{j-1}\frac{2k+1}{2n-1+2k},
\end{equation*}
where $s$ is the filter strength.
\end{restatable}
Evidently, the expression in Lemma~\ref{lem:lemfermz} can be calculated classically in time polynomial in $t$ and (in fact entirely independent of $n$), and the rotation angles in the   circuit of Figure~\ref{fig:round} then configured accordingly. This concludes the proof that our protocol runs in time polynomial in $n$ and $t$.

\end{proof}

\thmkeyl*
\begin{proof}
As discussed in the main text, we begin by performing weak Schur sampling (i.e. transform to the Schur basis, measure $\lm$, transform back to the computational basis). Next, we want to implement the covariant measurement coming from acting on the highest weight state of $V_\lm$; this is precisely an example of our framework, so that we need to evaluate the various terms of Eq.~\eqref{eq:gamma}, so as to be able to apply Theorem~\ref{thm:main}. Let us begin by introducing the specific setting of this example. First, the relevant Lie algebra is simply $\mathfrak g=\mathfrak{su}(d)$, which has a single ideal, and $\dim\mathfrak g=d^2-1$.  The Cartan subalgebra $\mathfrak a$ consists of the real traceless diagonal matrices (in the computational basis, say), and we can take the Ad-invariant inner product to just be  the usual Hilbert-Schmidt   inner product $(a,b)=\tr[ ab]$ (of course there is some ambiguity in how this is normalised, but different choices of normalisation do not affect the final answer). The simple roots are~\cite{fulton1991representation} $\alpha_i=\ketbra{i}-\ketbra{i+1}$, with $|\alpha_i|^2=2$. So the corresponding coroot is $\alpha^\vee=2\alpha/|\alpha_i|^2=\a$, and $\langle\mu,\alpha_i^\vee\rangle=(\mu,\alpha_i)$. The positive roots are $\ketbra{i}-\ketbra{j}$ for $i<j$, so that  Weyl vector  is given by $\varrho^\vee=\varrho={\rm diag}((d-1)/2,(d-3)/2, \ldots, -(d-1)/2)$; we will take it as the filter, i.e. set $H_0=\varrho^\vee$. The irreps (that appear in $(\mbc^d)^{\otimes t}$) are labelled by partitions of $t$, i.e. sequences $\lm=(\lm_1,\lm_2,\ldots,\lm_d)$  (we pad with zeros to get to length $d$ if necessary) such that $\sum_j \lm_j=t$. \\ 

\noindent
Let us now calculate the terms of Eq.~\eqref{eq:gamma}. First, we have
\begin{equation*}
\frac{\|\varrho^\vee\|_2^2}{\dim\g}=\frac1{4(d^2-1)}\sum_{j=1}^d(d+1-2j)^2=\frac{d}{12}
\end{equation*}
(note that $\mfg$ is already simple, so that there is no non-trivial minimisation over $j$ as in Eq.~\eqref{eq:gamma}). Next, what is $\bigl\|d\pi_{\lambda+\varrho}(H_0)\bigr\|_\infty=\bigl\|d\pi_{\lambda+\varrho}(\varrho^\vee)\bigr\|_\infty$? Well $\varrho^\vee$  is in the Cartan subalgebra (as recall by definition each $\a^\vee $ is), so that the eigenvalues of $d\pi_{\lambda+\varrho}(\varrho^\vee)$ are simply given by $\mu(\varrho^\vee)$ for the weights $\mu$ in the irrep $V_{\lm+\varrho}$; as $\varrho^\vee$ is dominant the largest value is 
\begin{align*}
    (\lm+\varrho)(\varrho^\vee) = \|\varrho^\vee\|_2^2 + (\lm,\varrho) &= \frac{d(d^2-1)}{12} + \sum_j \lm_j \Big(\frac{d+1-2j}{2}\Big)\\
    &= \frac{d(d^2-1)}{12} + \frac{(d+1)\sum_j \lm_j-2\sum_jj\lm_j}{2}\\
    &\leq \frac{d(d^2-1)}{12} + \frac{(d-1)\sum_j \lm_j}{2}\\
    &= \frac{d(d^2-1)}{12} + \frac{(d-1)t}{2}\\
    &\leq d(t+d^2)
\end{align*}
As the spectrum of $d\pi_{\lambda+\varrho}(\varrho^\vee)$ is symmetric about zero, this bound on the largest eigenvalue is immediately a bound on the spectral norm.
Finally, we have $\min_{\alpha\in\mcs }(\lambda,\alpha)$, where we recall that the simple root $\a_i$ acts as $(\lm,\a_i)=\lm_i-\lm_{i+1}$, and the minimum is over roots for which this does not vanish\footnote{Note that this set is non-empty unless $\lm_i=\lm_j$ for all $i,j$, in which case $\lm$ is trivial as an $\mfsu$-irrep}. Evidently, then, $\min_{\alpha\in\mcs }(\lambda,\alpha)\geq 1$, so that in total we have $\Gamma \geq (d/12)( d^2(t+d^2)^2)^{-1} \times 1 = 1/(12d(t+d^2)^2)$. As $|\Phi^+|=\binom{d}{2}$ and $\log(D_\lm)\leq \log(d^t)=t\log d$, Theorem~\ref{thm:main} now immediately yields the number-of-layers   statement of the present theorem.\\

Next, as in the previous example, we need to make sure that each layer is individually efficient to implement; we again defer discussion of the discretisation of the group algebra and the application of the controlled group actions to Appendix~\ref{sec:finite}. The remaining points, then, are the application of the unitary $C$ and the rotation $R(\xi)$. As $\varrho$ is already diagonal in the computational basis, and $d\pi_\lm(\varrho)$ is simply given by $\sum_{i=1}^t \varrho^{(i)}$ (where the superscript indicates the copy of the system on which the diagonal matrix $\varrho$ is acting)  the required behaviour of $C$ is simple; each computational basis string $\ket{i_1 i_2\cdots i_t}\in(\mbc^d)\tt$ is an eigenvector, whose eigenvalue can easily be calculated (with reversible arithmetic) from the known diagonal entries of $\varrho$, and then written into the ancilla register targeted by $C$. Finally, for the single qubit controlled rotation $R(\xi)$, the only potential problem is that the normalisation constant $Z_\lm$ could in principle turn out to be expensive to compute. We find, however, that
\begin{restatable}{lem}{lemrhoz}\label{lem:lemrhoz}
When we take $H_0=\varrho^\vee$, the  constant $Z_{\lm}$ takes the form
\begin{equation*}
Z_\lambda= \prod_{\alpha\in\Phi^+}\frac{\sinh \left(s\langle\lambda+\varrho,\alpha^\vee\rangle\right)} {\sinh \left(s\langle\varrho,\alpha^\vee\rangle\right)}\frac {s\langle\varrho,\alpha^\vee\rangle}{s\langle\lambda+\varrho,\alpha^\vee\rangle},
\end{equation*}
where $s$ is the filter strength.
\end{restatable}

Note that Lemma~\ref{lem:lemrhoz} actually applies to any group and irrep, as long as we pick the filter to be $\varrho^\vee$. 
In our present case we have $|\Phi^+|\in\mco({\rm poly}(d))$, so that this constant can evidently be evaluated efficiently; this concludes the proof.

\end{proof}

\section{Discretising the group algebra} \label{sec:finite}

In this appendix we discuss how to replace the somewhat formal object $\int_g \ket g$ that we have been using with an efficiently preparable state on finitely many qubits. The key will be the  explicit formula for the Haar measure recently given in Ref.~\cite{muger2025integral}.\\

We begin by recalling that, famously, for each simple root $\alpha_i$, the operators $E_{\alpha_i}$, $E_{-\alpha_i}$, and $H_i=[E_{\alpha_i},E_{-\alpha_i}]$ span a copy of $\mfsu(2)$, and that $d\pi(H_i)$ acts on $V(\mu)$ as $\langle\mu,\alpha_i^\vee\rangle$. With $\sigma_\pm=\frac12(\sigma_x\pm i\sigma_y)$ the raising and lowering operators (as explicit $2\times 2$ matrices)  there is then a homomorphism $\phi_i:\mathbf{SU}(2)\to G$ with $d\phi_i(\sigma_\pm)=E_{\pm\alpha_i}$ and $ d\phi_i(\sigma_z)=H_i $.  We will   write $Y_i=d\phi_i(\sigma_y)=-i(E_{\alpha_i}-E_{-\alpha_i})$. Now, let us fix a minimal  word $w_0=s_{i_1}s_{i_2}\cdots s_{i_p}$ for the longest Weyl element (recall that every element of the Weyl group can be written as a word in these reflections about the simple roots). Then $p=\lvert\Phi^+\rvert$, and (remarkably) the roots $\beta_j=s_{i_1}\cdots s_{i_{j-1}}(\alpha_{i_j})$ run through $\Phi^+$, with each occurring  once~\cite{muger2025integral}. Let us also write $m_j=\langle\varrho,\beta_j^\vee\rangle\in\{1,2,\ldots\}$; it is an integer because $\varrho$ is integral, and (as we have seen) it is at least $1$. Next, for $x\in[0,1]$ and
$w\in\mbc$ with $\lvert w\rvert=1$, let
\begin{equation*}
 s(x,w)=\begin{pmatrix} iw\sqrt{1-x^2} & ix\\ ix & -iw^{-1}\sqrt{1-x^2}\end{pmatrix} \in\mathbf{SU}(2),
\end{equation*}
and for $x\in[0,1]^p$ and $w\in(S^1)^p$ let
\begin{equation}\label{eq:psi}
 \Psi(x,w)=\phi_{i_1}(s(x_1,w_1))\,\phi_{i_2}(s(x_2,w_2))\cdots\phi_{i_p}(s(x_p,w_p)).
\end{equation}
Finally, let $\tau_m$ be the probability measure $2m\,x^{2m-1}dx$ on
$[0,1]$. Then we have~\cite{muger2025integral}

\begin{restatable}{lem}{lemmt}[M\"uger--Tuset, Ref.~\cite{muger2025integral}]\label{lem:mt}
Let $x_1,\ldots,x_p$, $w_1,\ldots,w_p$ and $t$ be independent, with $x_j\sim\tau_{m_j}$, $w_j$ uniform on $S^1$, and $t$ Haar random on the maximal torus of $G$. Then $\Psi(x,w)\,t$ is Haar random on $G$.
\end{restatable}

Now, we want to replace the integrals over these individual coordinates with finite sums, which we can do using standard results from the  theory of integration and orthogonal polynomials~\cite{szego1975orthogonal}. To that end, fix $\mathcal N\ge1$ and let $u=\lceil\log_2(2\mathcal N+1)\rceil$, so that $2^u>2\mathcal N$. For each $m\ge1$, let $x_{m,\ell}\in(0,1)$ and $c_{m,\ell}>0$, $\ell=0,\ldots,\mathcal N$, be the nodes and weights of the $(\mathcal N+1)$-point Gauss rule for $\tau_m$. That is,
\begin{equation*}
 \sum_{\ell=0}^{\mathcal N}c_{m,\ell}\,f(x_{m,\ell})    =\int_0^1f\,d\tau_m=2m\int_0^1f(x)\,x^{2m-1}\,dx
\end{equation*}
for every polynomial $f$ of degree at most $2\mathcal N+1$ (note that taking $f=1$
shows that $\sum_\ell c_{m,\ell}=1$); this is an instance of the so-called Gauss--Jacobi rule. We write $\nu_{\mathcal N}$ for the distribution  of $\Psi(x,w)$ when all coordinates are independent, $x_j=x_{m_j,\ell}$ with probability $c_{m_j,\ell}$, and $w_j=e^{2\pi ik/2^u}$ with $k$ uniform on $\{0,\ldots,2^u-1\}$. 
Finally, let us introduce the ``maximal root spin'' $\varsigma(V)=\max_{\mu,\a}  \langle\mu,\alpha^\vee\rangle $ where $\mu$ is taken over the weights in $V$, and $\a$ over the simple roots.  Its relevance for us is the following design-like property:
\begin{restatable}{lem}{lemexact}\label{lem:exact}
Let $\pi$ be a unitary representation of $G$ on $V$ with $\varsigma(V)\le\mcn$, and let $X\in{\rm End}\, V$ commute with the maximal torus. Then
\begin{equation*}
\int\pi(g)X\pi(g)^\dagger\,d\nu_\mcn(g)=\int_G\pi(g)X\pi(g)^\dagger\,dg .
\end{equation*}
\end{restatable}
The idea behind Lemma~\ref{lem:exact}  is that the matrix entries of $\pi(\phi_i(s))$ are polynomials of degree at most $\varsigma(V)$ in the entries of $s\in\mathbf{SU}(2)$, which the root-of-unity average over each $w_j$ and the Gauss rule for each $x_j$ will then integrate exactly. In order to apply it, we will need to control the root spins of a few representations:
\begin{restatable}{lem}{lemspins}\label{lem:spins}
Let $V$ and $V'$ be finite-dimensional representations of $G$. Then:
\begin{enumerate}[(a)]
\item If $V'\subseteq V$ then $\varsigma(V')\le\varsigma(V)$; moreover, $\varsigma(V\otimes V')\le\varsigma(V)+\varsigma(V')$.
\item If $\lambda=T\omega$ then $\varsigma(V_\lambda)\le T\varsigma(V_\omega)$, and if furthermore $T\ge2$ then $\varsigma(V_{\lambda-\alpha})\le T\varsigma(V_\omega)$ for every $\alpha\in\mcs$. For every $\lambda$ and every $\alpha\in\mcs$ we have $\varsigma(V_{2\lambda-\alpha})\le2\varsigma(V_\lambda)$.
\item The spinor irreps of $\mathrm{Spin}(2n)$ and the defining irrep of $\mathbf{SU}(d)$ have $\varsigma=1$. Hence $\varsigma(V_{t\omega})\le t$ in the setting of Theorem~\ref{thm:ferm}, and $\varsigma(V_\lambda)\le t$ for every irrep $V_\lambda$ of $\mathbf{SU}(d)$ appearing in $(\mbc^d)^{\otimes t}$.
\end{enumerate}
\end{restatable}
\noindent
The next lemma records what starts to break when we replace the Haar measure by $\nu_\mcn$ in our earlier arguments:
\begin{restatable}{lem}{lemround}\label{lem:round}
Suppose that $H_0\in\mfa$, and let $M'\in G_\mbc$. Then, if $s$ is as in Theorem~\ref{thm:main}, $\alpha\in\mcs$, $\kappa=\lambda-\alpha/2$, $R\ge1$ and $\mcn\ge2R\,\varsigma(V_\lambda)$, we have $\int\Phi_\kappa(F_gM')\,d\nu_\mcn(g)\le\bigl(1+2^{-R}/3\bigr)\,Z_\kappa\,\Phi_\kappa(M')$.
\end{restatable}
\noindent
We are now ready to state our main result on the finite label modification, which in particular will imply that  Theorem~\ref{thm:main} holds as stated when the label is prepared in $\ket{\nu_\mcn}$, with  $\mcn$ satisfying the appropriate lower bound ($\mcn=t$ for Theorem~\ref{thm:ferm} and $\mcn\in\mco(t\log(dt))$  for Theorem~\ref{thm:keyl}). We have:
\begin{restatable}{thm}{thmfinite}\label{thm:finite}
Choose the maximal torus such that $H_0\in\mfa$, and run our procedure with the label register of every round prepared in the state
\begin{equation*}
 \ket{\nu_{\mathcal N}}=\bigotimes_{j=1}^{p}\bigg[\Bigl(\sum_{\ell=0}^{\mathcal N}\sqrt{c_{m_j,\ell}}\,\ket{\ell}\Bigr) \otimes\Bigl(2^{-u/2}\sum_{k=0}^{2^u-1}\ket k\Bigr)\bigg],
\end{equation*}
where the $j$th pair of registers holds $(\ell_j,k_j)$, and the label stands for $g=\Psi(x,w)$ with $x_j=x_{m_j,\ell_j}$ and $w_j=e^{2\pi ik_j/2^u}$.  If $\mcn\ge\varsigma(V_\lambda)$, then every round succeeds with certainty, and Lemma~\ref{lem:close} holds with $d\bg$ replaced by $d\nu_{\mathcal N}^{\otimes L}$ in the formula for $r_L$. Moreover, if $\mathcal N\ge2R\,\varsigma(V_\lambda)$ with $R=\lceil\log_2(51/\Gamma)\rceil$, then $r_L\le D_\varrho D_\lambda^2e^{-\Gamma L/152}$; if $\lambda=T\omega$ with $T\ge2$ and $\mathcal N\ge T\varsigma(V_\omega)$, then $r_L\le D_\omega^4e^{-\Gamma L/38}$.

\end{restatable}

\begin{proof}
The analysis behind Theorem~\ref{thm:main} depends on the distribution of the labels in only a few places; we go through them in turn to make sure nothing breaks in a way that can't be fixed by taking $\mcn$ large enough. Note first that, by Lemma~\ref{lem:spins}(b), the hypotheses of the theorem  imply that $\mcn\ge\varsigma(V_\lambda)$. Now,  by Lemma~\ref{lem:exact} we have the completeness relation $\int K_g^\dagger K_g\,d\nu_\mcn(g)=\frac{1}{Z_\lambda}\int\pi_\lambda(F_g)^\dagger\pi_\lambda(F_g)\,d\nu_\mcn(g)=\id$,
which is the only property of the label used in the proof of Lemma~\ref{lem:circ}. Indeed, with the label register prepared in $\ket{\nu_\mcn}$, the computation there goes through with $\int_G dg\,\ket g$ replaced by the corresponding sum over labels with amplitudes $\nu_\mcn(g)^{1/2}$, so that the success branch becomes $\frac12\sum_g\nu_\mcn(g)^{1/2}\ket g(K_g\ket x)\ket0\ket1$. By completeness this has norm exactly $1/2$ for every input, so one round of oblivious amplitude amplification again succeeds with certainty, after which measuring the label applies the Kraus operator $\nu_\mcn(g)^{1/2}K_g$.  After $L$ rounds, then, the effect of the record $\bg$ is now  $Z_\lambda^{-L}\widetilde{E}(\bg)$ with respect to the measure $\nu_\mcn^{\otimes L}$, instead of $d\bg$. Besides this, the proof of Lemma~\ref{lem:close} uses only that the procedure always returns an answer, so that $M^{(L)}(G)=\id$ (which is again completeness), and that $h$ is Haar random (which is used in the change of variables $g'=hk_R$, and in the application of Schur's lemma to $R_L(G)$). So Lemma~\ref{lem:close} holds with $d\bg$ replaced by $d\nu_\mcn^{\otimes L}$.\\

The rest of the proof is mostly what we might call ``pointwise in $\bg$'', being insensitive to the distribution whence a given element came, except when we appeal to Lemma~\ref{lem:avg} to perform an integral. 
In the case $\lm=t\om$ we used the first clause of Lemma~\ref{lem:avg} with $\kappa=\lambda-\alpha$ for $\alpha\in\mcs$. The proof of that statement integrates out one round at a time, each time using only $\int\pi_\kappa(F_g)^\dagger\pi_\kappa(F_g)\,dg=Z_\kappa\id$. As $\varsigma(V_{\lambda-\alpha})\le T\varsigma(V_\omega)\le\mcn$ by Lemma~\ref{lem:spins}(b), Lemma~\ref{lem:exact} with $X=e^{2s\,d\pi_\kappa(H_0)}$  shows that this also holds with $\nu_\mcn$ in place of the Haar measure. So $\int\chi_{\lambda-\alpha}(a(\bg))\,d\nu_\mcn^{\otimes L}(\bg)=D_{\lambda-\alpha}Z_{\lambda-\alpha}^L$, and Eq.~\eqref{eq:twocopy} follows as before. This proves the $\lm=t\om$ case of the present theorem.\\

Similarly, the derivation of Eq.~\eqref{eq:allweights} is pointwise in $\bg$, except for its use of the second statement of Lemma~\ref{lem:avg} with $\kappa=\kappa_\alpha=\lambda-\alpha/2$. The proof of that statement writes $\Phi_\kappa(M)=\Phi_\kappa(F_{g_L}M')$ with $M'=F_{g_{L-1}}\cdots F_{g_1}$, integrates out $g_L$, and inducts on $L$. By Lemma~\ref{lem:round}, with $\nu_\mcn$ in place of the Haar measure each step of this induction picks up a factor of at most $1+\delta$, where $\delta=2^{-R}/3\le\Gamma/153$ by our choice of $R$. Hence
\begin{equation*}
 \int\Phi_{\kappa_\alpha}(M)\,d\nu_\mcn^{\otimes L}(\bg)\le(1+\delta)^LZ_{\kappa_\alpha}^L\le e^{\Gamma L/152}Z_{\kappa_\alpha}^L ,
\end{equation*}
and using this in Eq.~\eqref{eq:allweights} in place of Lemma~\ref{lem:avg} gives $r_L\le D_\varrho D_\lambda^2e^{-\Gamma L/76}e^{\Gamma L/152}=D_\varrho D_\lambda^2e^{-\Gamma L/152}$. This proves the general case of the present theorem.
\end{proof}

It remains to see that a round with the finite label can be implemented efficiently. First, $\ket{\nu_\mcn}$ is a product state on $p=\lvert\Phi^+\rvert$ pairs of registers, of $\lceil\log_2(\mcn+1)\rceil$ and $u$ qubits respectively. The second register of each pair can just be prepared by a layer of Hadamard gates, and the first in a fixed state with the $\mcn+1$ known amplitudes $\sqrt{c_{m_j,\ell}}$, which costs $\mco(\mcn)$ gates once the Gauss--Jacobi nodes and weights have been computed classically (in time polynomial in $\mcn$). Second, the controlled action of $g=\Psi(x,w)$ factorises as
\begin{equation*}
 \pi_\lambda(\Psi(x,w))=\pi_\lambda\bigl(\phi_{i_1}(s(x_1,w_1))\bigr)\cdots\pi_\lambda\bigl(\phi_{i_p}(s(x_p,w_p))\bigr),
\end{equation*}
where the $j$th factor is controlled only by the $j$th pair of registers. To implement each factor, note that $s(x,w)=D_wR_xD_w$, where $D_w=\operatorname{diag}(w^{1/2},w^{-1/2})$ and $R_x=i\sigma_ze^{i\theta\sigma_y}$ with $x=\sin\theta$. Taking $w^{1/2}=e^{\pi ik/2^u}$, we have $\pi(\phi_i(D_w))=\exp\bigl(\pi ik\,d\pi(H_i)/2^u\bigr)$, which (expanding $k$ in binary, as in our implementation of $C$ in the proof of Theorem~\ref{thm:ferm}) is a product of $u$ singly-controlled gates $\exp\bigl(\pi i2^b\,d\pi(H_i)/2^u\bigr)$, each diagonal in a weight basis. Similarly, $\pi(\phi_i(R_x))=e^{\pi i\,d\pi(H_i)/2}e^{i\theta\,d\pi(Y_i)}$, whose second factor, controlled on the first register of the pair, is a sequence of $\mcn+1$ gates $e^{i\theta_\ell\,d\pi(Y_i)}$, with $\theta_\ell=\arcsin x_{m_j,\ell}$, each controlled on that register holding the value $\ell$. In both of our applications every $e^{ic\,d\pi_\lambda(H_i)}$ and $e^{ic\,d\pi_\lambda(Y_i)}$ is a product over the $t$ copies of a gate acting on two neighbouring modes (for $\mathrm{Spin}(2n)$) or on a single qudit (for $\mathbf{SU}(d)$), so that the controlled group action costs ${\rm poly}(p,\mcn,t)$ gates.

\section{Further minutiae}\label{sec:fm}

\noindent
In this appendix we supply proofs of the various auxiliary lemmas  (restated for convenience).

\lemsample*
\begin{proof}
Recall that we are dealing with an arbitrary semisimple Lie group $G$ with Lie algebra $\mfg$, and considering the uniform coherent state learning problem on an irrep $V_\om$ of $G$. So,  the ``truth'' is a state $\ket{v_y}$ given by acting on the highest weight state with some fixed Haar random $g$, which we would like to determine. As in the main text,  the probability density of the PGM outputting a given state $\ket{v_x}$  is simply given by ${\rm tr}\,[E_x\ketbra{v_y}{v_y}\tt ] =D_\lm q^t$,  where $q=\lvert \braket{v_x}{v_y}\rvert^2$.  Taking $x$ to be distributed according to the output distribution of the PGM, $q$ becomes a random variable whose moments we can easily calculate:
\begin{equation}\label{eq:qmom}
 \mbe\, [q^k]=\int q^k\big(D_{t\omega}\,q^{t}\big)\,d\mu_G=D_{t\omega}\int q^{t+k}\,d\mu_G=\frac{D_{t\omega}}{D_{(t+k)\omega}}=\prod_{\beta\in\mathcal A}\frac{t+a_\beta}{t+a_\beta+k},
\end{equation}
where we have again used Schur's lemma, as well as the Weyl dimension formula,  Eq.~\eqref{eq:dim}. Here  the product is over the   positive roots $\b$ of the Lie algebra $\mfg$ of $G$ such that $\langle\omega,\beta^\vee\rangle>0$; we will denote the size of the set $\mca$ of such roots by $m$. We have also   written $a_\b := \langle\varrho,\b^\vee\rangle/\langle\om,\b^\vee\rangle$, with $\varrho$ the Weyl vector.   \\

At this point we have a little trick: the right-hand side of  Eq.~\eqref{eq:qmom}  is a product of $m$ factors, each of the form $c/(c+k)$ for $c=t+a_\beta$. Recall that if  $E$ is an exponential random variable with rate $c>0$ (meaning that it has density $ce^{-ct}$ on $t\ge0$), then $e^{-E}$ has $k$\textsuperscript{th} moment $c/(c+k)$ (as is revealed by an elementary calculation).  So  Eq.~\eqref{eq:qmom} can equivalently be thought of as  the $k$\textsuperscript{th} moment of $e^{-S}$, where $S=\sum_{\beta\in\mathcal A}
E_\beta$ is a sum of independent exponential random variables   of rate $t+a_\beta$. As the two (bounded) random variables $q$ and $e^{-S}$ therefore have the same $k$th moment for every
$k$, they have the same distribution. So, under the PGM, $-\log q$ is distributed as a sum of $m$  independent exponential random variables! This is going to simplify the analysis, as we can just work with this sum of simple independent variables. For example, the mean squared error is given by $\mbe [1-q]$; taking $k=1$ in  Eq.~\eqref{eq:qmom} and using that the average of an exponential random variable  of rate $c$ is $1/c$, we then have
\begin{equation*}
    \mbe [1-q] = \mbe[1 - e^{-S}] \leq \mbe[S] = \expect\Big[\sum_{\beta\in\mathcal A}E_\beta\Big] = \sum_{\beta\in\mathcal A} \frac{1}{t+a_\b} \leq \frac mt.
\end{equation*}
Evidently, then, in order to   bound the error of our PGM, we will need to take a number of copies of order $m$. More formally, to bound how often the error exceeds $\varepsilon$ we can use Markov's inequality, $\Pr\{Z>z\}\le\expect Z/z$ for a nonnegative random variable $Z$, which we will apply to some quantity that is large exactly when $q$ is small. For example, we can consider  $Z=q^{-t/2}$, for which we have
\begin{equation*}
 \expect q^{-t/2}=\expect e^{tS/2}
 =\prod_{\beta\in\mathcal A}\expect e^{tE_\beta/2}
 =\prod_{\beta\in\mathcal A}\frac{t+a_\beta}{t+a_\beta - t/2}\le2^m   ,
\end{equation*}
where we have used that $\mbe [e^{cE_\beta}]=(t+a_\b)/(t+a_\b-c)$. 
We can now use  Markov's inequality to conclude
\begin{equation*}
  \Pr\{1 - \lvert \braket{v_x}{v_y}\rvert ^2>\varepsilon^2\}=\Pr\{q^{-t/2}>(1-\varepsilon^2)^{-t/2}\}\le2^m(1-\varepsilon^2)^{t/2}  \le2^me^{-\varepsilon^2 t/2}  ;
\end{equation*}
 this can be made at most $\delta$ by taking $t\in \mco((m+\log(1/\delta))/\varepsilon^2)$.
\end{proof}

\lemcirc*
\begin{proof}
    Let us follow along the circuit construction and see that it produces the target answer.
We begin by creating an equal superposition over group elements (via, for example, an inverse QFT), and then coherently apply the controlled group action to the state $\ket x$ of the $V_\lm$ register (which will initially be the $t$ copies   $\ket{v_y}\tt$ of our unknown state). The next step is to compute  the eigenvalues of $A$ into an ancilla (the third register from the top in Figure~\ref{fig:round}). Specifically, we want to apply a unitary $C$ such that, if  the spectral decomposition of $A$ is $A=\sum_\xi \xi\,\Pi_{\xi}$, where $\Pi_{\xi}$ projects onto the eigenspace with eigenvalue $\xi$, we have $C(\ket x\ket 0) = \sum_\xi (\Pi_{\xi}\ket{x})\ket \xi$ (we don't care how $C$ acts when the ancilla is non-zero).  The next step is to, controlled on the first ancilla register, rotate the ``flag  ancilla'' from $\ket 0$ to  $q_{\xi}\ket0+p_{\xi}\ket1$, where $p_{\xi}= e^{s\xi}/(2\sqrt{Z_\lambda})$, and $q_{\xi}=\sqrt{1-p_{\xi}^2}$. Next, we can apply $C^\dagger$, which resets the first ancilla register to $\ket0$, and finally a controlled action by $g$. At this point in the story we have thus effected the transformation 
\begin{align*}
  \ket 0 \ket x \ket0 \ket0  &\mapsto \int_G dg\;\ket g \pi_\lambda(g)^\dagger \ket x \ket0 \ket0 \\
  &\mapsto\int_G dg\;\ket g \sum_\xi \Pi_{\xi}\pi_\lambda(g)^\dagger \ket x \ket \xi \ket0 \\
  &\mapsto \int_G dg\;\ket g \sum_\xi \Pi_{\xi}\pi_\lambda(g)^\dagger\ket x  \ket \xi (q_{\xi}\ket0+p_{\xi}\ket1) \\
  &\mapsto \int_G dg\;\ket g \sum_\xi \Pi_{\xi}\pi_\lambda(g)^\dagger \ket x  \ket 0 (q_{\xi}\ket0+p_{\xi}\ket1) \\
  &\mapsto \int_G dg\;\ket g \sum_\xi \pi_\lambda(g)\Pi_{\xi}\pi_\lambda(g)^\dagger\ket x  \ket 0 (q_{\xi}\ket0+p_{\xi}\ket1) 
\end{align*}
Now, since $\sum_\xi p_{\xi}\Pi_{\xi}=e^{sA}/(2\sqrt{Z_\lambda})$ and $\pi_\lambda(g)e^{sA}\pi_\lambda(g)^\dagger=\pi_\lambda(F_g)=\sqrt{Z_\lm} K_g$, the final state above is
  \begin{equation*}
   \begin{aligned}
   W(\ket0\ket x\ket0\ket0)={}&\underbrace{\frac{1}{2}\int_G dg\;\ket g (K_g\,\ket x)\ket0\ket1}_{\text{success}}+\underbrace{\int_G dg\;\ket g \pi_\lambda(g)\Bigl(\sum_\xi q_{\xi}\Pi_{\xi}\Bigr)\pi_\lambda(g)^\dagger \ket x\ket0\ket0}_{\text{failure}} .
   \end{aligned}
  \end{equation*}
Measuring the flag ancilla would therefore land us in the ``success'' branch with probability $1/4$, 
so that a single round of oblivious amplitude amplification brings us to the success branch with certainty. At this point, simply measuring the group algebra is equivalent to having implemented our target measurement on the initial state, with the state $\ket x$ of the $V_\lm$ register collapsing to $K_g\ket x/\|K_g\ket x\|$ for the measured $g$; this is what we want.
\end{proof}

\lemclose*
\begin{proof}
    Recall that as a POVM the PGM   assigns to every measurable set $C\subseteq G$
of possible answers the effect $M_\lambda(C)=D_\lambda\int_C P_v(g)\,dg$, where we have introduced the shorthand $P_v(g)$ to denote the projector onto the state given by hitting the highest weight state with a given $g$.  On the other hand,   the procedure that we have described will ascribe (using $\boldsymbol{1}$ to denote the indicator function) the effect
\begin{align}
M^{(L)}(C)&=Z_\lambda^{-L}\iint\boldsymbol 1\{hk_R(\boldsymbol g)\in C\}\;\pi_\lambda(h)\widetilde{E}(\boldsymbol g)\pi_\lambda(h)^\dagger\,dh\,d\boldsymbol g\nonumber\\
&=Z_\lambda^{-L}\iint\boldsymbol 1\{hk_R(\boldsymbol g)\in C\}\;\big(e^{2\lm(a)}P_v(hk_R) + \pi_\lambda(h)S(\boldsymbol g)\pi_\lambda(h)^\dagger\big)\,dh\,d\boldsymbol g.\nonumber\\
&=:Z_\lambda^{-L}\iint\boldsymbol 1\{hk_R(\boldsymbol g)\in C\}\, e^{2\lm(a)}P_v(hk_R)  \,dh\,d\boldsymbol g\ +\ R_L(C).\label{eq:split}
\end{align}
Now,  focusing on  the leading part of  Eq.~\eqref{eq:split}, let us   fix a record $\mathbf g$ and do the $h$ integral first. By the invariance of the Haar measure and the change of variables $g'=hk_R$ this just becomes 
\begin{equation}\label{eq:good}
    Z_\lambda^{-L} \int e^{2\lm(a)}\left[\int \boldsymbol 1\{g' \in C\}\ P_v(g') dg'\right]\,d\boldsymbol g = \Big [\frac1{D_\lambda Z_\lambda^L}\int e^{2\lambda(a)}\,d\mathbf g\Big ]M_\lambda(C),
\end{equation}
where $M_\lambda(C)$ is as before the effect associated to $C$ by the ideal PGM. Meanwhile, the residual term $R_L(C)$ of  Eq.~\eqref{eq:split}   is positive for every $C$, because $S\succeq0$, and gives another (unnormalised) POVM   on the same outcome space. We can use it to obtain our desired  expression for the bracketed constant in  Eq.~\eqref{eq:good}; indeed, by Schur's lemma 
\begin{equation*}
R_L(G)= \frac{1}{Z_\lambda^L D_\lambda} \int d\boldsymbol{g} \tr S(\boldsymbol g)\ \id_{V_\lm} = \frac{1}{Z_\lambda^L D_\lambda}\int d\boldsymbol{g} [\chi_\lambda(a)-e^{2\lambda(a)}]\ \id_{V_\lm}=r_L \id_{V_\lm}.
\end{equation*}
As $M^{(L)}(G)=\id_{V_\lm}$  we conclude that we have  implemented $M^{(L)}=(1-r_L)\,M_\lambda+R_L$.
\end{proof}

\lemavg*
\begin{proof}
Let us begin with the first statement. Using the KAK decomposition of $M$ and the cyclicity of the trace, we have
\begin{align*}
    \chi_\kappa(a) = \tr \exp[2d\pi_\kappa(a(\bg))] &= \tr \big( \pi_\kappa(k_L) \exp[d\pi_\kappa(a(\bg))] \pi_\kappa(k_R^{-1}) \pi_\kappa(k_R )\exp[d\pi_\kappa(a(\bg))] \pi_\kappa(k_L^{-1})\big)\\
    &= \tr[\pi_\kappa(M) \pi_\kappa(M)\ad]\\
    &= \tr[\pi_\kappa(F_{g_L})\cdots \pi_\kappa(F_{g_1}) \pi_\kappa(F_{g_1})\ad\cdots \pi_\kappa(F_{g_L})\ad]\\
    &= \tr[\pi_\kappa(F_{g_L})\cdots \big(\pi_\kappa (g_1) \exp[2sd\pi_\kappa(H_0)] \pi_\kappa(g_1)\ad\big)\cdots \pi_\kappa(F_{g_L})\ad]
\end{align*}
Now, by Schur's lemma, integrating over $g_1$ replaces the ``middle factor'' with $Z_\kappa \id$; iterating and then taking a final trace over the remaining $\id$ gives the first statement of the lemma. For the second statement, we begin by noticing that, by  left invariance (Eq.~\eqref{eq:inv}) we can ``split off the first factor'' to write   $\Phi_\kappa(M)=\Phi_\kappa(F_{g_L}M')=\Phi_\kappa(e^{sH_0}g^{-1}_LM')$. By the product
formula Eq.~\eqref{eq:product}, its average over $g_L$ is $\Phi_\kappa(e^{sH_0})\Phi_\kappa(M')$, and
$\Phi_\kappa(e^{sH_0})=Z_\kappa$ by combining Eqs.~\eqref{eq:spherical-value}
and~\eqref{eq:Zorbital}. Now we can just induct on $L$.
\end{proof}

\lemgap*
\begin{proof}
Let us set up some notation. We write $z=\lambda+\varrho$, take $N=\langle z,\alpha^\vee\rangle\ge2$, let $\Lambda=\lVert d\pi_{z}(H_0)\rVert_\infty$, and set $s=1/(10\Lambda)$. Further let $\delta_\lambda:=\min_{\alpha\in\mathcal S}(\lambda,\alpha)$ and $m_0:=\min_j\lVert(H_0)_j\rVert^2/\dim\mathfrak g_j$ so that (recalling Eq.~\eqref{eq:gamma}) $\Gamma=m_0\delta_\lambda/\Lambda^2$ and $c_s=4s^2e^{-2/5}m_0$. Finally, we also write $\varphi(\tau)=\log I_{sH_0}(z-\tau\alpha)$ for $\tau\in[0,N]$. Since
$z-N\alpha=s_\alpha z$, we note that the line segment $z-\tau\a$ for $\tau\in[0,N]$ lies  in the convex hull $\operatorname{conv}W(z)$ of the action of the Weyl group on $z$, and further that $\varphi(0)=\varphi(N)$.
Now, by Eq.~\eqref{eq:Zorbital}, $\log(Z_\lambda/Z_{\lambda-t\alpha})=\varphi(0)-\varphi(t)$.
Write $X_g=(\alpha,\Ad_gH_0)$. Then differentiating with respect to $\tau$ (under the integral sign) gives $\varphi''(\tau)=4s^2\Var_\tau(X_g)$, with the
variance taken with respect to the probability measure with density $p_\tau(g)dg=e^{2s(z-\tau\alpha,\Ad_gH_0)}/I_{sH_0}(z-\tau\alpha) dg$.\\

Next, we claim that $\lvert(z',\mathrm{Ad}_gH_0)\rvert\le\Lambda$ for all $g\in G$ and all $z'\in\operatorname{conv}W(z)$. Let us start by considering the vertices, taking $z'=w(z)$ and $g'=n_w^{-1}g$. Then by the Weyl invariance of the inner product, we have $(z',\mathrm{Ad}_gH_0)=(z,\mathrm{Ad}_{g'}H_0)$. Now, for a highest weight vector $\lvert v_\mu\rangle$ and $Y\in i\g$, we have $\langle v_\mu\rvert d\pi_\mu(Y)\lvert v_\mu\rangle=(\mu,Y)$; applying this with $\mu=z$ and $Y=\mathrm{Ad}_{g'}H_0$ then gives
\begin{equation*}
\lvert(z',\mathrm{Ad}_gH_0)\rvert=\bigl\lvert\langle v_{z}\rvert\,\pi_{z}(g')\,d\pi_{z}(H_0)\,\pi_{z}(g')^\dagger\lvert v_{z}\rangle\bigr\rvert\le\Lambda.
\end{equation*}
The map $z'\mapsto(z',\mathrm{Ad}_gH_0)$ is linear, so the bound carries over to convex combinations, and we conclude $\lvert(z',\mathrm{Ad}_gH_0)\rvert\le\Lambda$ for all $g\in G$ and all $z'\in\operatorname{conv}W(z)$, the desired outcome of this little paragraph.  \\

So,  by the previous paragraph and $s=1/(10\Lambda)$, we have  $\lvert 2s(z-\tau\a,\mathrm{Ad}_gH_0)\rvert\le1/5 $, so that the numerator of $p_\tau$ is at least $e^{-1/5}$. The denominator  is an average of such exponentials, so it is at most $ e^{1/5}$; it follows that  $p_\tau\ge e^{-2/5}$ pointwise in $g$.  Since a
variance can always be written as $\min_c\E(X-c)^2$, we get
\begin{equation*}
\Var_\tau(X)=\min_c\int(X_g-c)^2p_\tau\,dg\ge e^{-2/5}\min_c\int(X_g-c)^2\,dg=e^{-2/5}\Var_{\mu_G}(X).
\end{equation*}
Now, $\alpha$ (being a root) lies in some simple ideal $\g_j$, so that 
\begin{equation*}
    \mbe_{g\sim\mu_G} X_g=\mbe_{g\sim\mu_G}(\alpha,\Ad_gH_0)=(\alpha,\mbe_{g\sim\mu_G}\Ad_g((H_0)_j))=0,
\end{equation*}
as the object in the final right-hand slot is both in $\g_j$ and commutes with $G$, and so must be zero. The second moment, meanwhile (by Schur's lemma) is $\E_{\rm Haar}X_g^2=\|\alpha\|^2\|(H_0)_j\|^2/\dim\g_j$.
 Putting the last few paragraphs together, we conclude $\varphi''\ge c_s\|\alpha\|^2$.\\

The function $\psi(\tau)=\varphi(\tau)+\frac12c_s\|\alpha\|^2\tau(N-\tau)$ is
therefore convex, with $\psi(0)=\psi(N)=\varphi(0)$, so $\psi(t)\le\varphi(0)$.
This gives $\varphi(0)-\varphi(t)\ge\frac12c_s\|\alpha\|^2t(N-t)$. Using $N\|\alpha\|^2=2(\lambda,\alpha)+\|\alpha\|^2$, then immediately yields  the claim. For the constants, note $c_s\ge4e^{-2/5}\min_j(\|(H_0)_j\|^2/\dim\mathfrak g_j)/(100\Lambda^2)$, so 
$c_s\delta_\lambda\ge0.0268\,\Gamma\ge\Gamma/38$, and
$\frac12c_s\delta_\lambda\ge\Gamma/76$ (corresponding to the $t=1$ and $t=1/2$ cases of the lemma statement).
\end{proof}

\lemdims*
\begin{proof}
(a) Let $P$ project $V_\nu\otimes V_\sigma$ onto its Cartan component $V_{\nu+\sigma}$. As the representations are unitary, the orthogonal complement of $V_{\nu+\sigma}$ is invariant, so that $P$ commutes with $G$ (and in particular the maximal torus, implying that it preserves weight spaces). It follows that the map $y\mapsto P(y\otimes v_\sigma)$ shifts weights by $\sigma$.  It is also injective: if $P(y\otimes v_\sigma)=0$, then
$\langle\pi_\nu(g)v_\nu,y\rangle\langle\pi_\sigma(g)v_\sigma,v_\sigma\rangle=0$
for all $g$; the second factor is nonzero near $e$, so the (real-analytic) first factor vanishes near $e$, hence everywhere, and $y=0$. This implies $\dim V_\nu(\mu) \leq \dim V_{\nu+\sg}(\mu+\sg)$, which then gives the claimed character inequality and $D_\nu\le D_{\nu+\sigma}$; indeed, we   have
\begin{equation*}
\chi_\nu(a)e^{2\sigma(a)}=\sum_\mu\dim V_\nu(\mu)\,e^{2(\mu+\sigma)(a)}\le\sum_{\mu'}\dim V_{\nu+\sigma}(\mu')\,e^{2\mu'(a)}=\chi_{\nu+\sigma}(a),
\end{equation*}
where the inequality comes from the injectivity of our embedding.  Meanwhile, the immediate inclusion $V_{\nu+\sigma}\subseteq V_\nu\otimes V_\sigma$ gives the other inequality claimed in the lemma.\\

(b) To begin, notice that  with $v_\nu$ the highest weight vector, we have   $v_\nu\otimes f_\alpha v_\nu-f_\alpha v_\nu\otimes v_\nu\neq 0$; indeed, $f_\alpha v_\nu\neq0$ because $\langle \nu,\a^\vee\rangle\neq 0$, and $f_\alpha v_\nu\perp v_\nu$ because
they have different weights. Write $e_\beta=d\pi(E_\beta)$ for the simple raising operators. Then $e_\alpha f_\alpha v_\nu=[e_\alpha,f_\alpha]v_\nu=\langle\nu,\alpha^\vee\rangle v_\nu$. On the other hand, for $\beta\ne\alpha$, $e_\beta f_\alpha v_\nu=f_\alpha e_\beta v_\nu=0$, because $\beta-\alpha$ is not a root (if it were, $\a$ and $\b$ could not both be simple) and so $[E_\beta,E_{-\alpha}]=0$. Hence every simple raising operator, acting by the Leibniz rule, kills $v_\nu\otimes f_\alpha v_\nu-f_\alpha v_\nu\otimes v_\nu$. It is therefore a highest-weight vector of weight $2\nu-\alpha$, and it generates a copy of $V_{2\nu-\alpha}$ inside $V_\nu^{\otimes2}$.
\end{proof}

\lemfermz*
\begin{proof}
Let us write $v_g=\pi_\omega(g)v_\omega$, where $v_\omega$ is the reference highest-weight Gaussian state of the chosen parity. Our filter $A=d\pi_\lambda(H_0)$ is given by  $A=\sum_{r=1}^t h^{(r)}$, where $h=N_1-\tfrac12 \id$ is the   one-copy generator, with $N_1$ the number operator for the first mode. On $t$ copies the action then factorises, $e^{2sA}=(e^{2sh})^{\otimes t}$.
We should like to calculate
\begin{equation*}
Z_{t\omega}=\frac{\operatorname{tr}_{V_{t\omega}} e^{2sA}}{D_{t\omega}}=\tr \frac{P_{V_{t\om}}}{D_{t\om}} e^{2sA}=  \tr \int_G \bigl(|v_g\rangle\langle v_g|\bigr)^{\otimes t}\,dg\ e^{2sA}=\int_G \bigl(\langle v_g|e^{2sh}|v_g\rangle\bigr)^t\,dg,        
\end{equation*}
where we have used Schur's lemma to write the projector $P_{V_{t\om}}$ onto  $V_{t\om}$ as an integral. So, let us consider the one-copy expectation $\int_g \langle v_g|e^{2sh}|v_g\rangle$. Writing $p_g=\langle v_g|N_1|v_g\rangle$ for the probability that the first mode is occupied, we then have  $\langle v_g|e^{2sh}|v_g\rangle=(1-p_g)e^{-s}+p_g e^s=\cosh s+Y_g\sinh s$, where $ Y_g=2p_g-1$ is  a random variable whose moments we need to calculate. Now, since 
$2N_1-\id=i\gamma_1\gamma_2$, one sees that $Y_g$ is the $(1,2)$ entry of the covariance matrix of $v_g$. If $\Lambda$ is the  covariance matrix of the reference state, then this is equivalently $Y_g=u^{\mathsf T}\Lambda w
=\langle \Lambda^{\mathsf T}u,w\rangle$, where $u$ and $w$ are the first two columns of $g$, realised as a $2n\times 2n$ orthogonal matrix. For such a uniformly random element of $\mathbf{SO}(2n)$, the first column $u$ is uniformly distributed on the unit sphere in $\mbr^{2n}$, and $w$ on the unit sphere in the $2n-1$ dimensional space orthogonal to $u$. Now, as $\Lambda$ is antisymmetric and orthogonal~\cite{bravyi2004lagrangian}, $u$ is orthogonal to $\Lambda^\mst u$, and $Y_g=\langle \Lambda^{\mathsf T}u,w\rangle$ is the projection of a uniformly random $2n-1$ dimensional unit vector $w$ onto some unit vector in that space, which is distributed as $ f_Y(y)\sim 
(1-y^2)^{n-2}$. It follows (because the normalisation factors cancel) that we have
\begin{equation*}
    \mathbb E[Y^{2j}]
=\frac{\int_{-1}^1 y^{2j}(1-y^2)^{n-2}\,dy}{\int_{-1}^1 (1-y^2)^{n-2}\,dy}
=\frac{\int_0^1 x^{j-1/2}(1-x)^{n-2}\,dx} {\int_0^1 x^{-1/2}(1-x)^{n-2}\,dx}
=\frac{B(j+\tfrac12,n-1)}{B(\tfrac12,n-1)}
\end{equation*}
Using $B(p+1,q)/B(p,q)=p/(p+q)$ repeatedly then yields
\begin{equation*}
    \mathbb E[Y^{2j}]=\prod_{k=0}^{j-1}\frac{2k+1}{2n-1+2k},
\end{equation*}
whence the claim follows from $Z_{t\om}=\mbe (\cosh s+Y_g\sinh s)^t$, the binomial theorem, and the fact that the odd moments of $Y_g$ evidently vanish by symmetry.
\end{proof}

\lemrhoz*
\begin{proof}
First, the Weyl character formula (Eq.~\eqref{eq:weyl}) gives
\begin{equation*}
Z_\lambda(s)=\frac{\chi_\lambda(s\varrho^\vee)}{\dim V_\lambda}  =\frac{1}{\dim V_\lambda}\frac{\sum_{w\in W}\det(w)e^{2s\langle w(\lm+\varrho),\varrho^\vee\rangle}}{\sum_{w\in W}\det(w)e^{2s\langle w\varrho,\varrho^\vee\rangle}}=\frac{1}{\dim V_\lambda}\frac{\sum_{w\in W}\det(w)
e^{2s\langle \lm+\varrho,w\varrho^\vee\rangle}}{\sum_{w\in W}\det(w)e^{2s\langle \varrho,w\varrho^\vee\rangle}},
\end{equation*}
where we have used that the Weyl group is orthogonal with respect to the inner product.  Now, applying the Weyl denominator  formula (Eq.~\eqref{eq:weyldom}) to  the dual root system (which has Weyl vector $\rho^\vee$ and positive roots given by the positive coroots $\alpha^\vee$) gives   
\begin{align*}
Z_\lambda(s)&=  \frac{1}{\dim V_\lambda}\frac{\prod_{\a\in\Phi^+}\bigl(e^{s\a(\lm+\varrho)}-e^{-s\a(\lm+\varrho)}\bigr)}{\prod_{\a\in\Phi^+}\bigl(e^{s\a(\varrho)}-e^{-s\a(\varrho)}\bigr)}\\
&=  \frac{1}{\dim V_\lambda}\frac{\prod_{\a\in\Phi^+}\sinh(s\a(\lm+\varrho))}{\prod_{\a\in\Phi^+}\sinh(s\a(\varrho))}\\
&=  \frac{1}{\dim V_\lambda}\frac{\prod_{\a\in\Phi^+}\sinh(s\langle \lm+\varrho,\a^\vee\rangle)}{\prod_{\a\in\Phi^+}\sinh(s\langle \varrho,\a^\vee\rangle)}
\end{align*}

\noindent
Finally, using Weyl's dimension formula (Eq.~\eqref{eq:dim}) to rewrite $\dim V_\lm$ immediately yields the result.
\end{proof}

\lemexact*
\begin{proof}
Recall that we use $d\nu_\mcn$ to denote the measure obtained by sampling elements of the form Eq.~\eqref{eq:psi} with the $x$ and $w$ coordinate drawn as described in the beginning of Appendix~\ref{sec:finite}.
Let us first see how the root spin $\varsigma(V)$ controls the matrix entries of $\pi\circ\phi_i$, for a fixed simple root $\alpha_i$. The reflection $s_i$ permutes the weights of $V$, and $\langle s_i\mu,\alpha_i^\vee\rangle=-\langle\mu,\alpha_i^\vee\rangle$; hence $\lvert\langle\mu,\alpha_i^\vee\rangle\rvert\le\varsigma(V)$ for every weight $\mu$ of $V$. These numbers are the eigenvalues of $d\pi(H_i)=d(\pi\circ\phi_i)(\sigma_z)$, so if we decompose the unitary representation $\pi\circ\phi_i$ of $\mathsf{SU}(2)$ into irreps, only spins $j$ with $2j\le\varsigma(V)$ occur. The spin-$j$ irrep can be realised on the symmetric subspace of $(\mbc^2)^{\otimes 2j}$, with $s\in\mathsf{SU}(2)$ acting as $s^{\otimes 2j}$, so its matrix entries are homogeneous polynomials of degree $2j$ in the four entries of $s$. A change of basis takes linear combinations of matrix entries, so in any basis of $V$ the entries of $\pi(\phi_i(s))$ are polynomials of degree at most $\varsigma(V)$ in the entries of $s$. So are their complex conjugates, as $\bar s_{11}=s_{22}$ and $\bar s_{12}=-s_{21}$ for $s\in\mathsf{SU}(2)$ (this is the first hint of the ``design-like'' behaviour that we will encounter).\\

Now fix two vectors $e,e'$ of some basis of $V$, and let $f(g)=\langle e\rvert\pi(g)X\pi(g)^\dagger\lvert e'\rangle$; it suffices to show that $\int f\,d\nu_\mcn=\int_Gf\,dg$. Every element of the maximal torus has the form $e^{iH}$ with $H\in\mfa$, and $\pi(e^{iH})=e^{i\,d\pi(H)}$ acts on each weight space $V(\mu)$ as the scalar $e^{i\mu(H)}$. As $X$ preserves the weight spaces, it therefore commutes with $\pi(t)$ for every $t$ in the maximal torus, so that $f(gt)=f(g)$. So by Lemma~\ref{lem:mt} we have $\int_Gf\,dg=\E f(\Psi(x,w)t)=\E f(\Psi(x,w))$, where the $x_j\sim\tau_{m_j}$ and the $w_j$ (uniform on $S^1$) are independent. By definition, $\int f\,d\nu_\mcn=\E f(\Psi(x,w))$ as well, but now with the $x_j$ distributed according to the Gauss rule and the $w_j$ uniformly on the $2^u$-th roots of unity (again all independent). Now, expanding $\pi(\Psi(x,w))=\prod_j\pi(\phi_{i_j}(s(x_j,w_j)))$ (and $\pi(\Psi(x,w))\ad$) in our basis and multiplying everybody out, we see that $f(\Psi(x,w))$ is a finite sum of products $\prod_{j=1}^pF_j(s(x_j,w_j))$, where each $F_j(s)$ is a matrix entry of $\pi(\phi_{i_j}(s))$ times the complex conjugate of another, and so (by the above) a polynomial of degree at most $2\varsigma(V)\le2\mcn$ in the entries of $s$. As the $2p$ coordinates are independent under both laws, the expectation of each such product factorises over $j$. It therefore suffices to show that, for each $m\ge1$, every monomial $s_{11}^{n_1}s_{12}^{n_2}s_{21}^{n_3}s_{22}^{n_4}$ with $n_1+n_2+n_3+n_4\le2\mcn$, evaluated at $s=s(x,w)$, has the same expectation when $x\sim\tau_m$ and $w$ is uniform on $S^1$, as when $x$ is distributed according to the Gauss rule for $\tau_m$ and $w$ is uniform on the $2^u$-th roots of unity. At $s=s(x,w)$ this monomial is (a constant times) $w^{n_1-n_4}(1-x^2)^{(n_1+n_4)/2}x^{n_2+n_3}.$
Now, the average of $w^n$ over the $2^u$-th roots of unity is $1$ if $2^u$ divides $n$ and $0$ otherwise, so it agrees with the average $\delta_{n0}$ over $S^1$ whenever $\lvert n\rvert<2^u$; here $\lvert n_1-n_4\rvert\le2\mcn<2^u$. Hence both expectations vanish unless $n_1=n_4$, in which case what remains is the polynomial $(1-x^2)^{n_1}x^{n_2+n_3}$, of degree $n_1+n_2+n_3+n_4\le2\mcn$, which the Gauss rule then integrates exactly for us.
\end{proof}

\lemspins*
\begin{proof}
(a) A subrepresentation $V'\subseteq V$ is invariant under the commuting operators $d\pi(a)$, so it is spanned by the weight vectors it contains, and its weights are weights of $V$. For the tensor product, $a\in\mfa$ acts on $V\otimes V'$ as $d\pi(a)\otimes\id+\id\otimes d\pi'(a)$, so if $v\in V(\mu)$ and $v'\in V'(\mu')$ then $v\otimes v'$ is a weight vector of weight $\mu+\mu'$. Such vectors span $V\otimes V'$, so its weights are the sums $\mu+\mu'$, and $\langle\mu+\mu',\alpha_i^\vee\rangle\le\varsigma(V)+\varsigma(V')$.\\

(b) The vector $v_\omega^{\otimes T}$ has weight $T\omega$ and  is killed by every raising operator, so it generates a copy of $V_{T\omega}$ inside $V_\omega^{\otimes T}$; the first claim then follows from (a). Now let $T\ge2$ and $\alpha\in\mcs$. As $\mcs$ is the same for $\lambda$ and for $\omega$, and $\omega$ is integral, we have $\langle\omega,\alpha^\vee\rangle\ge1$. So by Lemma~\ref{lem:dims}(b), $2\omega-\alpha$ is dominant and $V_{2\omega-\alpha}\subseteq V_\omega^{\otimes2}$. Moreover, the proof of Lemma~\ref{lem:dims}(a) shows that $V_{\nu+\sigma}\subseteq V_\nu\otimes V_\sigma$ for dominant integral $\nu,\sigma$; taking $\nu=(T-2)\omega$ and $\sigma=2\omega-\alpha$ gives $V_{\lambda-\alpha}\subseteq V_{(T-2)\omega}\otimes V_{2\omega-\alpha}$. By (a) and the first claim, $\varsigma(V_{\lambda-\alpha})\le(T-2)\varsigma(V_\omega)+2\varsigma(V_\omega)=T\varsigma(V_\omega)$. Finally, for any $\lambda$ and $\alpha\in\mcs$ we have $\langle\lambda,\alpha^\vee\rangle\ge1$ by integrality, so Lemma~\ref{lem:dims}(b) gives $V_{2\lambda-\alpha}\subseteq V_\lambda^{\otimes2}$, and (a) gives $\varsigma(V_{2\lambda-\alpha})\le2\varsigma(V_\lambda)$.\\

(c) The numbers $\langle\mu,\alpha_i^\vee\rangle$ are the eigenvalues of $d\pi(H_i)$, so they do not depend on how we normalise the inner product, and we may use the normalisations of Appendix~\ref{sec:app}; in both cases every root has $\lvert\alpha\rvert^2=2$, so that $\alpha^\vee=\alpha$. For $\mathrm{Spin}(2n)$, the weights of the two spinor irreps are the vectors $\frac12(\pm1,\ldots,\pm1)$ (with an even, respectively odd, number of minus signs)~\cite{fulton1991representation}; in the Fock space realisation these are the weights of the occupation number basis states. Pairing such a weight $\mu$ with the simple roots $e_i-e_{i+1}$ and $e_{n-1}+e_n$ gives $\mu_i-\mu_{i+1}$ and $\mu_{n-1}+\mu_n$, both of which lie in $\{-1,0,1\}$. For $\mathsf{SU}(d)$, the weights of $\mbc^d$ are the $\varepsilon_k$ with $\varepsilon_k(a)=a_{kk}$ (the weights of the computational basis vectors $\ket k$), and $\langle\varepsilon_k,\alpha_i^\vee\rangle=(\varepsilon_k,\ketbra i-\ketbra{i+1})=\delta_{ki}-\delta_{k,i+1}\in\{-1,0,1\}$. So in both cases $\varsigma\le1$, with equality because the highest weight of a nontrivial irrep pairs positively with some simple coroot. The remaining two claims now follow: in the setting of Theorem~\ref{thm:ferm} we have $\lambda=t\omega$ with $\omega$ a spinor weight, so that (b) applies, and an irrep $V_\lambda$ of $\mathsf{SU}(d)$ appearing in $(\mbc^d)^{\otimes t}$ is a subrepresentation of it, so that (a) applies.
\end{proof}

\lemround*
\begin{proof}
Throughout, we write $\Lambda=\lVert d\pi_{\lambda+\varrho}(H_0)\rVert_\infty$, so that $s=1/(10\Lambda)$, and $A_\sigma=d\pi_\sigma(H_0)$ for a dominant integral $\sigma$ (so $A=A_\lambda$).  First, as $\alpha\in\mcs$, Lemma~\ref{lem:dims}(b) shows that $2\kappa=2\lambda-\alpha$ is dominant integral, and that $V_{2\kappa}\subseteq V_\lambda^{\otimes2}$. So we may apply Eq.~\eqref{eq:iwasawa} to $2\kappa$, which gives $e^{2\kappa(A(B))}=\lVert\pi_{2\kappa}(B)v_{2\kappa}\rVert$ for every $B\in G_\mbc$ (with $A(B)$ the Iwasawa coordinate), and hence
\begin{equation*}
 \Phi_\kappa(B)=\int_G\bigl\lVert\pi_{2\kappa}(Bh)v_{2\kappa}\bigr\rVert\,dh .
\end{equation*}
Next, for $h\in G$, let $y_h=\pi_{2\kappa}(M'h)v_{2\kappa}$, which is nonzero as $\pi_{2\kappa}(M'h)$ is invertible, and let $\hat y_h=y_h/\lVert y_h\rVert$. As usual, $\pi_{2\kappa}(F_g)^\dagger\pi_{2\kappa}(F_g)=\pi_{2\kappa}(g)e^{2sA_{2\kappa}}\pi_{2\kappa}(g)^\dagger$, so that $\bigl\lVert\pi_{2\kappa}(F_gM'h)v_{2\kappa}\bigr\rVert=\lVert y_h\rVert\sqrt{q_h(g)}$, where we have introduced $q_h(g)=\langle\hat y_h\rvert\,\pi_{2\kappa}(g)e^{2sA_{2\kappa}}\pi_{2\kappa}(g)^\dagger\lvert\hat y_h\rangle$.
By Eq.~\eqref{eq:iwasawa}  we therefore have
\begin{equation}\label{eq:phisplit}
 \int\Phi_\kappa(F_gM')\,d\nu(g)=\int_G\lVert y_h\rVert\Bigl(\int\sqrt{q_h(g)}\,d\nu(g)\Bigr)dh
\end{equation}
for $\nu$ either $\nu_\mcn$ or the Haar measure; we also note that the previous paragraph gives  $\int_G\lVert y_h\rVert\,dh=\Phi_\kappa(M')$.\\

Let us bound the range of $q_h$. As $V_{2\kappa}\subseteq V_\lambda^{\otimes2}$, the operator $A_{2\kappa}$ is a restriction of $A\otimes\id+\id\otimes A$, so $\lVert A_{2\kappa}\rVert_\infty\le2\lVert A\rVert_\infty$. Moreover, $\lVert A\rVert_\infty\le\Lambda$. Indeed, as $H_0\in\mfa$, for any dominant integral $\sigma$ the norm $\lVert A_\sigma\rVert_\infty$ is the largest of the numbers $\pm\mu(H_0)$, over the weights $\mu$ of $V_\sigma$. As the set of weights is Weyl invariant, and $\pm H_0$ have Weyl conjugates $a_\pm\in\mfa_+$, this equals $\max_\pm\max_\mu\mu(a_\pm)=\max_\pm\sigma(a_\pm)$, where the last step is as in Section~\ref{sec:gc} (every weight is $\sigma$ minus a non-negative combination of simple roots). Since $\varrho(a_\pm)\ge0$, this gives $\lVert A\rVert_\infty=\max_\pm\lambda(a_\pm)\le\max_\pm(\lambda+\varrho)(a_\pm)=\Lambda$. Altogether, $\lVert2sA_{2\kappa}\rVert_\infty\le4s\Lambda=2/5$, so that $q_h(g)\in[e^{-2/5},e^{2/5}]$, and in particular $\lvert q_h(g)-1\rvert\le e^{2/5}-1<1/2$, for all $g,h\in G$. The same bound gives $Z_\kappa\ge e^{-1/5}$: by the proof of Lemma~\ref{lem:avg},
\begin{equation*}
Z_\kappa=\Phi_\kappa(e^{sH_0})=\int_G\bigl\lVert e^{sA_{2\kappa}}\pi_{2\kappa}(h)v_{2\kappa}\bigr\rVert\,dh\ge e^{-s\lVert A_{2\kappa}\rVert_\infty}\ge e^{-1/5}.
\end{equation*}
Moving on, for $\lvert q-1\rvert<1$ the binomial series gives $\sqrt q=\sum_{r\ge0}\binom{1/2}{r}(q-1)^r$; let $P_R(q)$ be its truncation to the terms with $r\le R$. As $\lvert\binom{1/2}{r}\rvert$ is decreasing in $r$, with $\lvert\binom{1/2}{2}\rvert=1/8$, we have for $\lvert q-1\rvert\le1/2$ and $R\ge1$ that $\bigl\lvert\sqrt q-P_R(q)\bigr\rvert\le\sum_{r> R}2^{-r}/8={2^{-R}}/8 $. Now, $P_R(q_h(g))$ is a fixed linear combination of the powers $q_h(g)^r$ with $0\le r\le R$, and $q_h(g)^r=\langle\hat y_h^{\otimes r}\rvert\,\pi_{2\kappa}(g)^{\otimes r}\,X_r\,\bigl(\pi_{2\kappa}(g)^{\otimes r}\bigr)^\dagger\,\lvert\hat y_h^{\otimes r}\rangle$, with $X_r=\bigl(e^{2sA_{2\kappa}}\bigr)^{\otimes r}$, is a matrix element of a twirl in the representation $V_{2\kappa}^{\otimes r}$, where $X_r$ is diagonal in a basis of weight vectors since $H_0\in\mfa$. By Lemma~\ref{lem:spins}(a) and (b), $\varsigma(V_{2\kappa}^{\otimes r})\le r\,\varsigma(V_{2\lambda-\alpha})\le2r\,\varsigma(V_\lambda)\le2R\,\varsigma(V_\lambda)\le\mcn$. So Lemma~\ref{lem:exact} gives $\int q_h^r\,d\nu_\mcn=\int_Gq_h^r\,dg$ for each $r\le R$, and hence $\int P_R(q_h)\,d\nu_\mcn=\int_GP_R(q_h)\,dg$. Therefore
\begin{equation*}
 \int\sqrt{q_h}\,d\nu_\mcn\le\int P_R(q_h)\,d\nu_\mcn+\frac{2^{-R}}8=\int_GP_R(q_h)\,dg+\frac{2^{-R}}8\le\int_G\sqrt{q_h}\,dg+\frac{2^{-R}}4 .
\end{equation*}

Finally, multiplying by $\lVert y_h\rVert$, integrating over $h$, and using Eq.~\eqref{eq:phisplit}, we find
\begin{equation*}
\int\Phi_\kappa(F_gM')\,d\nu_\mcn(g)\le\int_G\Phi_\kappa(F_gM')\,dg+\frac{2^{-R}}4\,\Phi_\kappa(M')=\Bigl(Z_\kappa+\frac{2^{-R}}4\Bigr)\Phi_\kappa(M'),
\end{equation*}
where we have used the evaluation $\int_G\Phi_\kappa(F_gM')\,dg=Z_\kappa\Phi_\kappa(M')$, which follows from the identities Eqs.~\eqref{eq:inv} and~\eqref{eq:product}. As $Z_\kappa\ge e^{-1/5}$ and $e^{1/5}/4<1/3$, the right-hand side is, as desired, at most $(1+2^{-R}/3)Z_\kappa\Phi_\kappa(M')$. This concludes proceedings. 
\end{proof}

\end{document}